\documentclass[reprint,superscriptaddress,amsmath,amssymb,aps,longbibliography,prx]{revtex4-2}
\usepackage{dcolumn, comment, amsmath, amsfonts, physics, mathcomp, bm, mathtools}
\usepackage{float}
\usepackage{graphicx}
\usepackage{ascmac, fancybox}
\usepackage[normalem]{ulem}

\usepackage{placeins, tcolorbox}
\usepackage[dvipsnames]{xcolor}
\usepackage[colorlinks,citecolor=Blue,linkcolor=Red,breaklinks=true]{hyperref}  

\begin{document}
\preprint{APS/123-QED}

\title{Modular Spread Complexity in Intrinsic Topological Order: \\ Extinction Rules and Level--Rank Duality}

\author{Sogen Ikegami}
\email{ikegami-sogen443@g.ecc.u-tokyo.ac.jp}
  \affiliation{Department of Applied Physics, The University of Tokyo, Tokyo 113-8656, Japan}
\author{Yukitoshi Motome}
  \email{motome@ap.t.u-tokyo.ac.jp}
  \affiliation{Department of Applied Physics, The University of Tokyo, Tokyo 113-8656, Japan}

\date{\today}

\begin{abstract}
Entanglement characterizes the structure of quantum states, 
while quantum complexity organizes their dynamics. 
Establishing a direct connection between these two perspectives is a central challenge, 
particularly for states with intrinsic topological order, 
whose entanglement reflects underlying algebraic data. 
Here, we develop such a connection by investigating
modular spread complexity for fixed-point
ground states of the Levin--Wen string-net model.
In this framework, a quantum state evolves under its modular Hamiltonian, 
and the modular spread complexity measures its spreading over the corresponding Krylov basis, 
thereby probing which features of its entanglement structure are encoded in modular dynamics.
We first prove that the modular spread complexity vanishes identically
if and only if the input category is pointed, 
providing an exact categorical criterion for the absence of nontrivial modular spreading.
For non-pointed categories, we show that logarithms of quantum dimensions 
generate the candidate oscillation frequencies, 
while vacuum-fusion constraints impose systematic extinction rules on these oscillations.
For input categories given by integrable representations of affine Lie algebras,
we derive these rules 
from representation-theoretic congruence classes and distinguish algebraic frequency extinction from dynamical
cancellations in the Lanczos kernel. 
Finally, we establish an exact equivalence of modular spreading between the level--rank partners
$\widehat{\mathfrak{su}}(n)_k$ and $\widehat{\mathfrak{su}}(k)_n$ for $n,k\geq2$.
Although they realize distinct topological phases, their full time-dependent Krylov-site probability distributions coincide.
Our results establish an analytic dictionary between categorical entanglement data and Krylov-space dynamics, 
connecting quantum dimensions, fusion constraints, and level--rank duality 
to spreading, oscillations, and frequency extinction in intrinsically topologically ordered states.

\end{abstract}

\maketitle

\section{Introduction}
\label{sec:introduction}

Quantum many-body systems exhibit phases of matter that cannot be understood 
solely in terms of local order parameters and spontaneous symmetry breaking. 
Prominent examples include topologically ordered phases~\cite{wenVacuumDegeneracyChiral1989,
wenTopologicalOrdersRigid1990,wenChiralLuttingerLiquid1990,laughlinAnomalousQuantumHall1983,kitaevFaulttolerantQuantumComputation2003} 
and symmetry-protected topological phases~\cite{wenTopologicalOrdersRigid1990,
guTensorentanglementfilteringRenormalizationApproach2009, chenSymmetryProtectedTopological2013, senthilSymmetryProtectedTopologicalPhases2015},
which lie beyond the conventional Ginzburg--Landau--Wilson paradigm. 
Characterizing these phases requires probes of the nonlocal structures encoded in 
their many-body wave functions, 
and quantum entanglement provides a powerful means of accessing such information.

Entanglement diagnostics, such as the entanglement entropy and the entanglement spectrum, 
capture complementary aspects of the nonlocal structure encoded in quantum many-body states.
Both are derived from the reduced density matrix: 
the entanglement entropy characterizes the overall distribution of its eigenvalues, 
whereas the entanglement spectrum resolves their detailed structure and degeneracies.
For topologically ordered states, the universal subleading contribution to the entanglement entropy 
determines the total quantum dimension of the underlying topological phase~\cite{kitaevTopologicalEntanglementEntropy2006,
levinDetectingTopologicalOrder2006}, 
while the low-lying entanglement spectrum can reveal universal features of physical edge excitations, 
as exemplified by the Li--Haldane correspondence~\cite{liEntanglementSpectrumGeneralization2008,
chandranBulkedgeCorrespondenceEntanglement2011,ciracEntanglementSpectrumBoundary2011,qiGeneralRelationshipEntanglement2012}.
These results demonstrate that universal information 
about topologically ordered ground states is encoded at multiple levels in 
the spectral structure of the reduced density matrix.

Alongside these developments, 
quantum complexity has emerged as a framework for organizing quantum many-body 
dynamics by quantifying how states or operators explore an accessible space under a specified evolution~\cite{nielsenGeometricApproachQuantum2006,nielsenQuantumComputationGeometry2006,brownComplexityActionBlack2016,jeffersonCircuitComplexityQuantum2017,chapmanDefinitionComplexityQuantum2018,parkerUniversalOperatorGrowth2019}.
Krylov-space methods implement this idea by 
mapping the evolution onto an effective one-dimensional 
chain~\cite{parkerUniversalOperatorGrowth2019,rabinoviciKrylovComplexity2025}.
The sites of this Krylov chain correspond to basis elements 
generated by repeatedly applying the evolution generator to the initial state or operator, 
and Krylov complexity quantifies the resulting spreading along the chain.
Operator Krylov complexity has been used to investigate operator growth 
and its relation to quantum chaos and 
integrability~\cite{parkerUniversalOperatorGrowth2019,dymarskyKrylovComplexityConformal2021,jianComplexityGrowthOperators2021,rabinoviciKrylovComplexityIntegrability2022}. 
Its state-based counterpart, commonly known as spread complexity, has been applied to quantum chaotic 
systems~\cite{balasubramanianQuantumChaosComplexity2022,jeongQuantumChaosSpread2026}, 
topological phases~\cite{caputaQuantumComplexityTopological2022,caputaSpreadComplexityTopological2023,camargoSpreadSpectralComplexity2024}, 
and quench 
dynamics~\cite{gautamSpreadComplexityEvolution2024,caputaLocalQuenchesKrylov2025,bentoKrylovComplexityDynamical2024}.
These applications 
demonstrate how Krylov-space methods reorganize quantum evolution into
propagation, oscillations, and characteristic time scales.

Bringing these perspectives together raises several fundamental questions. 
Under what conditions does the entanglement structure of a quantum state generate nontrivial Krylov dynamics? 
How is the algebraic information encoded in the reduced density matrix reflected 
in the resulting spreading and time dependence? 
Which distinctions between entanglement structures remain visible through such dynamics, 
and which become indistinguishable?

To address these questions, we consider an evolution generated directly from 
the entanglement structure of a quantum state. 
A natural framework is provided by modular evolution, 
whose generator is the modular Hamiltonian. 
It is defined as the negative logarithm of the reduced density matrix, 
and its spectrum forms the entanglement spectrum.
Thus, although a ground state is stationary under the physical Hamiltonian, 
its entanglement structure can generate nontrivial dynamics under modular evolution.
Applying the Krylov construction to this evolution yields modular Krylov complexity 
for operators and modular spread complexity for states~\cite{caputaKrylovComplexityModular2024}.
These quantities characterize modular evolution in the corresponding Krylov bases, 
thereby bridging the entanglement structure encoded in the reduced density matrix 
and the resulting dynamics in Krylov space.

Modular Krylov methods have been explored in a variety of settings.
For operators, modular Krylov complexity has been used to investigate local operator growth 
under modular flow in two-dimensional conformal field 
theories~\cite{khetrapalChaosOperatorGrowth2023,caminitiGeometricModularFlows2025}.
For states, modular spread complexity has been studied in quantum-mechanical systems, 
conformal field theories, and random modular Hamiltonians, revealing connections
with the entanglement spectrum and R\'enyi entropies~\cite{caputaKrylovComplexityModular2024}.
It has also been applied to holographic settings~\cite{vardianModularKrylovComplexity2026}
and generalized to non-Hermitian reduced density matrices in connection with 
pseudo-entropy~\cite{janaGeneralizationModularSpread2024}.
Despite these advances, a general principle connecting the algebraic data of 
topological order to modular Krylov dynamics has remained elusive.

To determine what modular Krylov dynamics reveals about topological order, 
we focus on exactly solvable ground states whose entanglement spectra
can be expressed analytically in terms of the algebraic data underlying topological order.
Specifically, we analyze fixed-point ground states of 
the Levin--Wen string-net model~\cite{levinStringnetCondensationPhysical2005}.
This model realizes a broad class of nonchiral topologically ordered states on two-dimensional lattices, 
and takes a unitary fusion category $\mathcal{C}$ as input; 
the corresponding bulk anyon theory is given by its Drinfeld center $Z(\mathcal{C})$~\cite{etingofFusionCategories2005a}.
For a contractible entanglement cut, the entanglement spectrum is determined
by the quantum dimensions of the boundary labels and their fusion multiplicities to the 
vacuum~\cite{levinDetectingTopologicalOrder2006,flammiaTopologicalEntanglementRenyi2009}.
This explicit structure enables us to establish exact connections between categorical input data and modular Krylov dynamics.

We first establish a sharp criterion for nontrivial modular spreading, 
whereby a state spreads over the Krylov basis generated by the modular Hamiltonian.
For a contractible cut with at least two boundary links, 
the modular spread complexity vanishes identically if and only if the input fusion category is pointed, 
that is, if every simple object in the input category, 
or equivalently every elementary string type of the Levin--Wen model, 
has unit quantum dimension.
In this case, the entanglement spectrum is flat on its support, 
and modular evolution changes the state only by an overall phase.
Importantly, vanishing modular spread complexity does not imply 
that the bulk anyon theory is Abelian: 
pointed input categories can give rise to non-Abelian bulk anyons, as exemplified
by certain twisted quantum doubles.
Conversely, every non-pointed input fusion category 
gives rise to nontrivial modular spreading. 
This result sharply separates the presence of topological entanglement 
from the nontriviality of the modular dynamics generated by the entanglement spectrum.

Second, for non-pointed inputs, we show that modular spread complexity exhibits oscillatory dynamics. 
Integer linear combinations of the logarithms of distinct quantum dimensions generate the candidate frequencies, 
while vacuum-fusion constraints determine which of them can occur. 
We refer to the systematic absence of candidate frequencies as frequency extinction. 
For input categories formed by integrable representations of affine Lie algebras 
at fixed levels~\cite{wittenQuantumFieldTheory1989,mooreClassicalQuantumConformal1989}, 
hereafter referred to as Wess--Zumino--Witten (WZW) categories, 
we derive extinction rules from representation-theoretic congruence charges.
In these categories, discrete congruence charges impose selection rules on fusion.
As modular energy levels depend only on quantum dimensions,
we determine which charge constraints are reflected in the modular energy levels
by systematically tracking the relations 
among modular energy levels, quantum dimensions, and congruence charges.
For $\widehat{\mathfrak{su}}(n)_k$ WZW categories, 
we show that the surviving charge information, which governs the resulting frequency extinctions, 
is reduced to at most $\mathbb{Z}_{\gcd(n,k,2)}$.
We further distinguish this algebraic extinction from additional exclusions 
due to the full vacuum-fusion constraints and from dynamical cancellations in the Lanczos kernel.

Finally, we establish an exact equivalence of modular spreading between 
the level--rank dual WZW input categories
$\widehat{\mathfrak{su}}(n)_k$ and $\widehat{\mathfrak{su}}(k)_n$, 
related by exchanging the rank and level.
For the same number of boundary links, 
their corresponding modular-energy distributions coincide
up to a uniform energy shift, as follows from the established level--rank correspondence 
between WZW categories~\cite{naculichGrouplevelDualityWZW1990,mlawerGrouplevelDualityWZW1991,nakanishiLevelrankDualityWZW1992}.
Consequently, all diagonal Lanczos coefficients differ by the same constant, 
while the off-diagonal coefficients coincide exactly. 
The corresponding effective Krylov Hamiltonians therefore 
differ only by a constant multiple of the identity, 
so their evolving states differ only by an overall phase.
The level--rank partners thus have identical full time-dependent 
Krylov-site probability distributions, 
a result stronger than the equality of their modular spread complexities alone.

Taken together, these results establish an analytic dictionary 
between the categorical structure of Levin--Wen entanglement spectra 
and modular Krylov dynamics. 
Pointedness determines whether nontrivial modular spreading can occur, 
quantum dimensions generate the candidate oscillation frequencies, 
vacuum-fusion constraints impose extinction rules, 
and level--rank duality produces an exact equivalence of the full probability dynamics. 
By reorganizing static entanglement-spectrum data into dynamical selection rules and exact equivalences, 
this dictionary directly exposes the underlying categorical structure. 
Our results thus provide a controlled setting for investigating how entanglement 
and complexity are connected in intrinsically topologically ordered states.

The remainder of this paper is organized as follows.
Section~\ref{sec:framework} introduces the modular Krylov framework
and its formulation in terms of orthogonal polynomials and a weighted spectral measure.
Section~\ref{sec:levin-wen} reviews the Levin--Wen model, 
formulates its entanglement spectrum within this framework, 
and establishes the criterion for nontrivial modular dynamics.
Section~\ref{sec:extinction-rule} develops the frequency extinction rules,
and Sec.~\ref{sec:level-rank-krylov} proves level--rank invariance.
Section~\ref{sec:case-study} applies the general framework to explicit input categories.
Section~\ref{sec:discussion} discusses the implications of our results, 
and Sec.~\ref{sec:conclusion} summarizes our findings and outlines future perspectives.

\begin{figure*}[t]
  \hypertarget{fig:overview}{}
  \includegraphics[width=2.0\columnwidth]{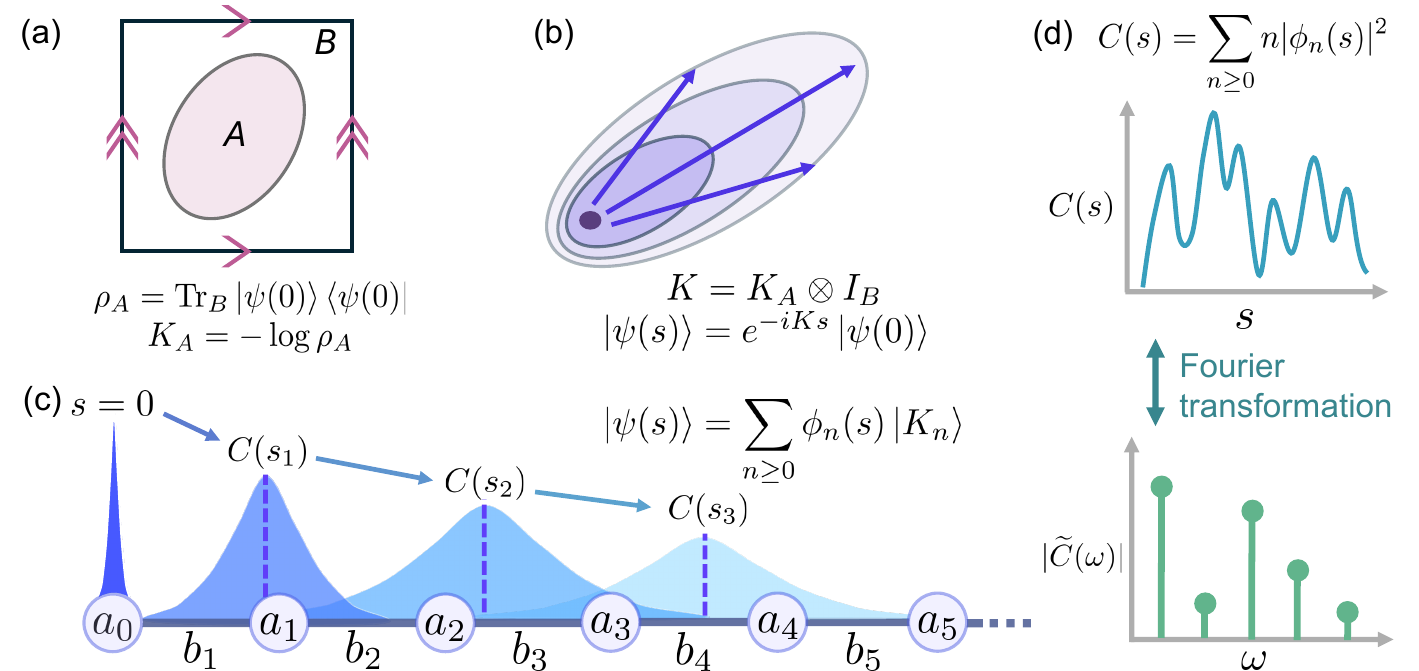}
  \caption{\label{fig:overview} 
  Schematic overview of the calculation of modular spread complexity.
  (a) The Hilbert space on a torus is partitioned into two subsystems $A$ and $B$,
  and the reduced density matrix and the modular Hamiltonian are constructed. 
  (b) The initial quantum state is evolved by the modular Hamiltonian, spreading over the Hilbert space.
  (c) The modular evolution is mapped onto a one-dimensional hopping model, known as the Krylov chain, 
  where entanglement information is encoded in the onsite potentials and hopping amplitudes.
  The modular spread complexity is given by the mean position of the wave packet along the Krylov chain.
  (d) Analysis of the modular spread complexity in the time and frequency domains reveals 
  properties of the original quantum state.
  }
\end{figure*}

\section{Modular Krylov framework}
\label{sec:framework}

In this section, we review the general framework of modular spread complexity.
Section~\ref{sec:modular-spread-complexity} introduces its definition,
and Sec.~\ref{sec:spectral-measure} describes an efficient method for computing it
using the spectral measure and orthogonal polynomials. 
In Sec.~\ref{sec:lanczos-cumulants}, we discuss the relation between the Lanczos coefficients and the cumulants
of the modular Hamiltonian, including a comparison with the moments and the modular return amplitude.

\subsection{Modular spread complexity}
\label{sec:modular-spread-complexity}

Let $\ket{\psi(0)} \in \mathcal{H}$ be a normalized bipartite pure state in a Hilbert space $\mathcal{H}$.
As illustrated in Fig.~\ref{fig:overview}(a), $\mathcal{H}$ is partitioned into the tensor product of the two subsystems $\mathcal{H}_A$ and $\mathcal{H}_B$.
The reduced density matrix $\rho_A$ and modular Hamiltonian $K_A$ are given by
\begin{align}
  \rho_A&=\Tr_B\ket{\psi(0)}\!\bra{\psi(0)}, \label{eq:reduced-density-matrix} \\
  K_A&=-\log\rho_A, \label{eq:modular-hamiltonian}
\end{align}
where $\Tr_B$ denotes the partial trace over $\mathcal{H}_B$~\cite{dalmonteEntanglementHamiltoniansField2022}.
Let $E_i$ denote a distinct eigenvalue of the modular Hamiltonian 
and $g_i$ its degeneracy.  
A Schmidt basis can then be chosen such that
\begin{align}
  \ket{\psi(0)}&=\sum_i\sum_{\alpha=1}^{g_i}e^{-E_i/2}\ket{i,\alpha}_A \ket{i,\alpha}_B.
  \label{eq:schmidt-modular-energy}
\end{align}
The unit trace condition of the reduced density matrix then implies that
$\sum_i g_i e^{-E_i}=1$.

Writing $K\equiv K_A\otimes I_B$, where $I_B$ is the identity operator on $\mathcal{H}_B$, 
the modular evolution is defined by
\begin{equation}
  \ket{\psi(s)}=e^{-isK}\ket{\psi(0)}.
  \label{eq:modular-evolution}
\end{equation}
As illustrated in Fig.~\ref{fig:overview}(b), the modular evolution spreads the initial state $\ket{\psi(0)}$ 
over the Hilbert space $\mathcal{H}$.
To measure this spreading,
we construct the Krylov basis $\{{\ket{K_n}}\}$ which spans the Krylov subspace~\cite{saadFrontMatter2003}
\begin{equation}
  \mathcal{K}_n=\mathrm{span}_{\mathbb{C}}\{\ket{\psi(0)},K\ket{\psi(0)},\ldots,K^{n-1}\ket{\psi(0)}\}.
  \label{eq:Krylov-subspace}
\end{equation}
The vectors in Eq.~\eqref{eq:Krylov-subspace} are orthonormalized using the Lanczos 
algorithm~\cite{lanczosIterationMethodSolution1950,viswanathRecursionMethodApplication1994}, 
which generates the Krylov basis $\{\ket{K_n}\}$ and the Lanczos coefficients $\{a_n\}$ and $\{b_n\}$.
We choose $\ket{K_0}=\ket{\psi(0)}$, $\ket{K_{-1}}=0$, and $b_0=0$.  
The Lanczos recursions read
\begin{equation}
  \begin{split}
    \ket{A_{n+1}}&=(K-a_n)\ket{K_n}-b_n\ket{K_{n-1}},\\
    \ket{K_{n+1}}&=b_{n+1}^{-1}\ket{A_{n+1}},
  \end{split}
  \label{eq:lanczos-vector-recursion}
\end{equation}
where
\begin{equation}
  \begin{split}
    a_n&=\bra{K_n}K\ket{K_n}, \\
    b_{n}^2&=\braket{A_{n}}.
  \end{split}
  \label{eq:lanczos-coefficients}
\end{equation}
The modular spread complexity is then defined as~\cite{caputaKrylovComplexityModular2024}
\begin{equation}
  C(s):=\sum_{n\geq0}n\abs{\braket{K_n}{\psi(s)}}^2. 
  \label{eq:modular-spread-complexity}
\end{equation}

The Lanczos recursions in Eq.~\eqref{eq:lanczos-vector-recursion} allow
the modular spread complexity to be interpreted in terms of a one-dimensional hopping model 
known as the Krylov chain.
In the Krylov basis, $K$ is represented by the Jacobi matrix
\begin{equation}
  K\ \widehat{=}\
  \begin{pmatrix}
  a_0 & b_1 & 0 & 0 & \cdots \\
  b_1 & a_1 & b_2 & 0 & \cdots \\
  0 & b_2 & a_2 & b_3 & \cdots \\
  0 & 0 & b_3 & a_3 & \cdots \\
  \vdots & \vdots & \vdots & \vdots & \ddots
  \end{pmatrix}.
  \label{eq:krylov-jacobi-matrix}
\end{equation}
Equivalently, this matrix can be interpreted as a one-dimensional non-uniform tight-binding Hamiltonian,
\begin{equation}
  \hat{H}_{\mathrm K}=\sum_{n\geq0}a_n\hat{c}_n^\dagger\hat{c}_n
  +\sum_{n\geq0}b_{n+1}
  \left(\hat{c}_n^\dagger\hat{c}_{n+1}
  +\hat{c}_{n+1}^\dagger\hat{c}_n\right),
\end{equation}
where $\hat{c}_n^\dagger$ and $\hat{c}_n$ are the creation and annihilation operators for a spinless fermion at
the $n$th site of the Krylov chain, corresponding to the Krylov basis state $\ket{K_n}$.
The initial state $\ket{\psi(0)}=\ket{K_0}$ is localized at the left edge of the chain, and the modular evolution spreads it along the chain.
Expanding the evolving state as
\begin{align}
  \ket{\psi(s)}&=\sum_{n\geq0}\phi_n(s)\ket{K_n},
\end{align}
the modular spread complexity can be interpreted as the mean position of the resulting wave packet on the
Krylov chain,
\begin{equation}
  C(s)=\sum_{n\geq0}n\abs{\phi_n(s)}^2,
  \label{eq:standard-spread-complexity}
\end{equation}
as illustrated in Fig.~\ref{fig:overview}(c).

\subsection{Weighted modular-energy measure and orthogonal polynomials}
\label{sec:spectral-measure}

The formulation of the Krylov basis in terms of orthogonal polynomials is useful 
for the efficient computation of modular spread complexity.
In this section, we introduce this formulation together with the weighted modular-energy measure, 
which plays a central role in the subsequent analysis.

The $n$th orthogonal polynomials $P_n(K)$ are defined as
\begin{equation}
  \ket{K_n} = P_n(K)\ket{K_0},
\end{equation}
with $P_0(K) = 1$ and $P_{-1}(K) = 0$.
The Lanczos recursions in Eq.~\eqref{eq:lanczos-vector-recursion} imply that the orthogonal polynomials 
$P_n(K)$ satisfy the recurrence relations
\begin{equation}
  \begin{split}
    \tilde{P}_{n+1}(K) &= (K-a_n)P_{n}(K) - b_n P_{n-1}(K), \\
    P_{n+1}(K) &= b_{n+1}^{-1}\tilde{P}_{n+1}(K),
  \end{split}
\end{equation}
where
\begin{align}
    a_n &= \bra{K_n}K\ket{K_n} = \expval{P_n(K)^\dagger KP_n(K)}{K_0}, \label{eq:lanczos-a-polynomials} \\
    b_{n}^2 &= \braket{A_{n}} = \expval{\tilde{P}_n(K)^\dagger \tilde{P}_n(K)}{K_0}. \label{eq:lanczos-b-polynomials}
\end{align}
Since $K$ is Hermitian and the Lanczos coefficients are real,
the polynomials $P_n$ and $\widetilde P_n$ have real coefficients;
hence $P_n(K)^\dagger=P_n(K)$ and
$\widetilde P_n(K)^\dagger=\widetilde P_n(K)$.
The orthonormal condition is
\begin{equation}
  \braket{K_m}{K_n} = \expval{P_m(K)P_n(K)}{K_0} = \delta_{mn}.
  \label{eq:orthonormal-condition-polynomials}
\end{equation}
The inner products in Eqs.~\eqref{eq:lanczos-a-polynomials}, \eqref{eq:lanczos-b-polynomials}, and \eqref{eq:orthonormal-condition-polynomials} 
are thus represented by expectation values of the polynomials.
These quantities can be evaluated by using the spectral distribution of the modular Hamiltonian.
Using the Schmidt decomposition in Eq.~\eqref{eq:schmidt-modular-energy}, 
the action of the modular Hamiltonian on the initial state is expressed as
\begin{align}
  K\ket{K_0} &= K\sum_{i,\alpha}e^{-E_i/2}\ket{i,\alpha}_A\ket{i,\alpha}_B \notag \\
  &= \sum_{i,\alpha}E_i e^{-E_i/2}\ket{i,\alpha}_A\ket{i,\alpha}_B.
\end{align}
Therefore, the expectation value of $f(K)$ for an arbitrary function $f$ is
\begin{equation}
  \expval{f(K)}{K_0} = \sum_{i,\alpha} f(E_i) e^{-E_i} = \sum_i f(E_i) g_i e^{-E_i},
\end{equation}
where, in the last equality,
we used the degeneracy of the $i$th modular energy level, $g_i$.
For convenience, we define the weighted modular-energy distribution $W(E)$ as
\begin{align}
  W(E_i) &= g_i e^{-E_i}.
\end{align}
Using this quantity, for example, the orthonormal condition in Eq.~\eqref{eq:orthonormal-condition-polynomials} is expressed as
\begin{equation}
  \sum_i W(E_i) P_m(E_i) P_n(E_i) = \delta_{mn}.
\end{equation}
We note that continuous modular-energy distributions can be treated analogously by replacing 
the discrete distribution with a density function and the sum with an integral.

Before proceeding to the modular spread complexity, we define the modular return amplitude, also known as the Loschmidt amplitude, as
\begin{equation} 
  G(s) := \expval{e^{-isK}}{K_0} = \sum_i W(E_i) e^{-isE_i}.
  \label{eq:modular-return}
\end{equation}
Its squared magnitude, referred to as the modular return probability, is expressed as 
\begin{equation}
  |G(s)|^2 = \sum_{i,j} W(E_i) W(E_j) e^{-is(E_i-E_j)}.
  \label{eq:modular-return-probability}
\end{equation}
Thus, the modular return probability contains oscillatory components with frequencies 
given by differences between modular energies. 
Introducing $\omega=E_i-E_j$, we can rewrite it as
\begin{align}
  |G(s)|^2 = \sum_{\omega} \sum_{i}W(E_i)W(E_i-\omega) e^{-is\omega}.
\end{align}
Thus, the Fourier component at frequency $\omega$ is given by $\sum_{i}W(E_i)W(E_i-\omega)$. 
Since $W(E_i)$ are nonnegative, the Fourier amplitude is nonzero if there exists at least one pair of modular energies 
$E_i$ and $E_j$ satisfying \mbox{$E_i-E_j=\omega$}.

The modular spread complexity can also be expressed in terms of the weighted modular-energy distribution and the orthogonal polynomials as
\begin{align}
  C(s) &= \sum_{n\geq0} n \abs{\matrixel{K_n}{e^{-isK}}{K_0}}^2 \nonumber \\
  &= \sum_{i,j} W(E_i) W(E_j) \nonumber \\
  & \qquad \times\left( \sum_{n\geq0} n P_n(E_i) P_n(E_j) \right) e^{-is(E_i-E_j)}.
  \label{eq:modular-spread-complexity-polynomials}
\end{align}
Thus, like the modular return probability, the modular spread complexity contains oscillatory components at frequencies \mbox{$\omega=E_i-E_j$}. 
Grouping terms with the same frequency $\omega$, we obtain
\begin{align}
  C(s) &= \sum_{\omega}\sum_{i} W(E_i)W(E_i-\omega) \nonumber \\
  & \qquad \times\left( \sum_{n\geq0}nP_n(E_i)P_n(E_i-\omega) \right) e^{-is\omega}.
\end{align}
The Fourier amplitude at frequency $\omega$ is therefore given by
\begin{equation}
  \widetilde{C}(\omega)=\sum_{i} W(E_i)W(E_i-\omega)\left( \sum_{n\geq0}nP_n(E_i)P_n(E_i-\omega)\right).
  \label{eq:modular-spread-complexity-fourier-amplitude}
\end{equation}
The quantity in large parentheses is the Lanczos kernel 
associated with the pair of modular energies $E_i$ and $E_i-\omega$. 
Unlike the modular return probability, for which all contributions to a given Fourier amplitude 
are nonnegative, the Lanczos kernel can have either sign. 
Consequently, even when pairs of modular-energy levels 
with nonzero weights satisfy $E_i-E_j=\omega$, 
their contributions to $\widetilde{C}(\omega)$ may cancel, 
causing the corresponding frequency to be absent from the modular spread complexity.

\subsection{Lanczos coefficients and cumulants}
\label{sec:lanczos-cumulants}

\begin{figure}
  \hypertarget{fig:dist}{}
  \includegraphics[width=0.9\columnwidth]{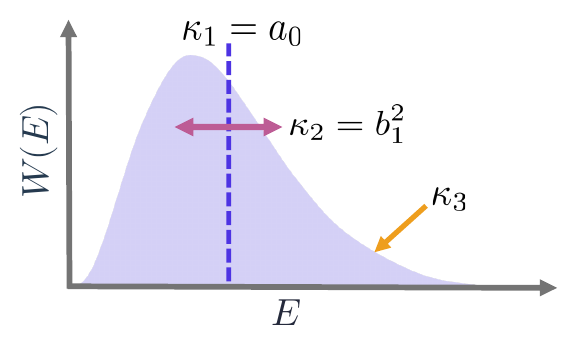}
  \caption{\label{fig:dist} 
  Schematic illustration of the weighted modular-energy measure $W(E)$ and its cumulants $\kappa_n$.
  }
\end{figure}

The two quantities, 
the modular return amplitude $G(s)$ and the modular spread complexity $C(s)$, 
encode information of the entanglement spectrum in different ways.
In this section, we discuss the relation between these quantities by introducing the statistical moments and cumulants of the weighted modular-energy distribution $W(E)$.

Defining the raw moments of the weighted modular-energy distribution as
\begin{equation}
  \mu_n:=\expval{K^n}=\sum_i W(E_i) E_i^n, 
  \label{eq:raw-moments}
\end{equation}
the modular return amplitude $G(s)$ in Eq.~\eqref{eq:modular-return} can be expressed as
\begin{equation}
  G(s) = \sum_{n\geq0} \frac{(-is)^n}{n!} \mu_n.
  \label{eq:modular-return-moments}
\end{equation}
Therefore, the modular return amplitude $G(s)$ encodes all raw moments $\mu_n$ of the weighted modular-energy distribution.
For the modular spread complexity, it was shown in Ref.~\cite{caputaKrylovComplexityModular2024} that the Lanczos coefficients can be
reconstructed from these raw moments.
In particular, the first two coefficients have direct interpretations in terms of entanglement measures:
\begin{equation}
  a_0=\mu_1=S_A,
  \qquad
  b_1^2=\mu_2-\mu_1^2=C_A,
\end{equation}
where $S_A$ and $C_A$ denote the entanglement entropy and the capacity of entanglement, 
respectively~\cite{yaoEntanglementEntropyEntanglement2010,deboerAspectsCapacityEntanglement2019,ariasProbingRGFlows2023,ariasSequencesResourceMonotones2023}. 

Here, we show that these relations can be organized more compactly and
systematically in terms of the cumulants of the weighted modular-energy distribution.
Defining cumulants $\kappa_n$ as~\cite{deboerAspectsCapacityEntanglement2019}
\begin{equation}
  \kappa_n:=\left. \frac{d^n}{dt^n} \log\expval{e^{tK}}\right|_{t=0},
\end{equation}
the first few Lanczos coefficients take the simple form
\begin{align}
    a_0 &= \kappa_1, \label{eq:a0} \\
    b_1^2 &= \kappa_2, \label{eq:b1} \\
    a_1 &= \kappa_1+\frac{\kappa_3}{\kappa_2}, \label{eq:a1} \\
    b_2^2 &=2\kappa_2+\frac{\kappa_4}{\kappa_2} -\frac{\kappa_3^2}{\kappa_2^2}. \label{eq:b2}
\end{align}
See Fig.~\ref{fig:dist}.
This cumulant representation separates the mean modular energy
$\kappa_1$ from the shift-invariant fluctuations encoded in
$\kappa_{n\geq2}$, and thus provides a transparent characterization of the
Lanczos coefficients in terms of the statistical properties of the modular Hamiltonian.

For critical free-fermion systems, the cumulants of the modular-energy
distribution can be obtained directly from the Rényi generating function~\cite{deboerAspectsCapacityEntanglement2019}. 
Each cumulant exhibits leading logarithmic scaling with the
subsystem size, $\kappa_n=O(\log L)$~\cite{calabreseEntanglementEntropyConformal2009}, 
whereas the raw moments generally contain products of 
lower-order cumulants and hence scale with
higher powers of $\log L$. This scaling behavior provides a further advantage of the
cumulant representation of the Lanczos coefficients.

\section{Levin--Wen model and its entanglement structure}
\label{sec:levin-wen}

To consider the modular spread complexity in topologically ordered states, 
we focus on the Levin--Wen string-net model~\cite{levinStringnetCondensationPhysical2005}, 
which provides a fixed-point Hamiltonian for a broad class of 
two-dimensional topological orders.
The model is defined on a trivalent lattice, with each link labeled by a 
simple object of a unitary fusion category $\mathcal{C}$. 
The corresponding bulk topological order is described by the Drinfeld center $Z(\mathcal{C})$, 
which forms a unitary modular tensor category~\cite{etingofFusionCategories2005a}.
In Sec.~\ref{sec:fixed-point-entanglement-spectrum}, we review the analytical expression of the
entanglement spectrum of the Levin--Wen model, which is determined by the underlying fusion category $\mathcal{C}$.
Using this expression, we discuss the modular spread complexity for two classes of fusion categories:
pointed fusion categories in Sec.~\ref{sec:pointed-fusion-categories} and non-pointed fusion categories in Sec.~\ref{sec:non-pointed-fusion-categories}.

\subsection{Entanglement spectrum}
\label{sec:fixed-point-entanglement-spectrum}

\begin{figure}[t]
  \hypertarget{fig:bipartition}{}
  \includegraphics[width=\columnwidth]{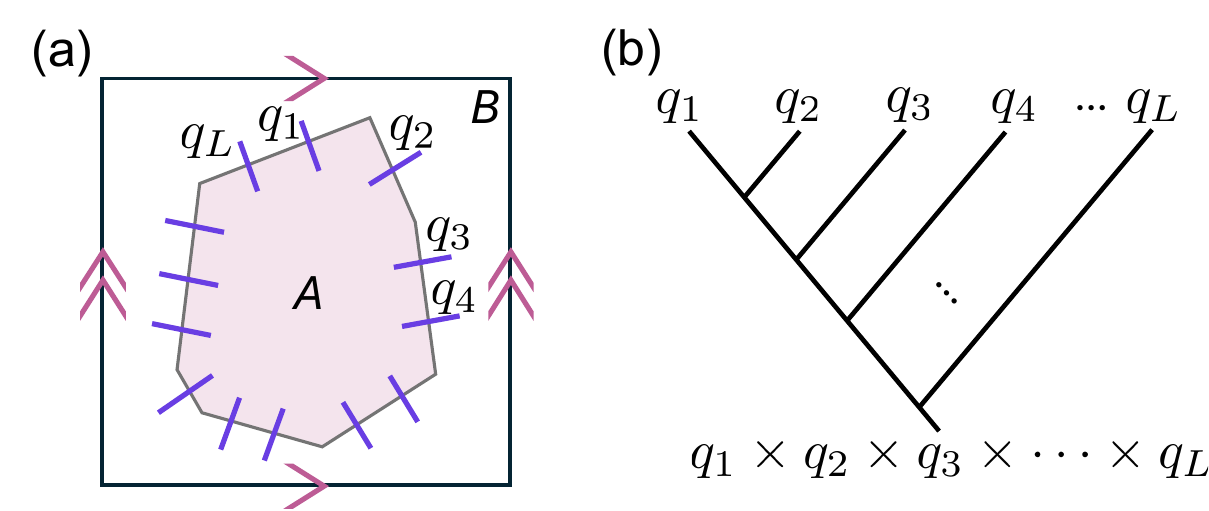}
  \caption{\label{fig:bipartition} 
  (a) Schematic illustration of a bipartition on a torus by a contractible entanglement cut. 
  To calculate the entanglement spectrum in Eq.~\eqref{eq:fixed-point-energy}, we assign edge labels $q_i$ to the links intersected by the entanglement cut.
  (b) Fusion diagram for the boundary labels $q_i$ along the entanglement cut.
  For a fixed boundary configuration $\boldsymbol{q}$, 
  the number of admissible fusion channels to the vacuum is given by the vacuum-fusion multiplicity
  $N_{q_1\cdots q_L}^{0}$. 
  }
\end{figure}

To calculate the entanglement spectrum of the Levin--Wen model on a torus, 
we consider a bipartition of the system into two subsystems $A$ and $B$.
For simplicity, we consider an entanglement cut that bounds a contractible region $A$ and intersects $|\partial A|=L$ links of the string-net lattice.
Let $\mathcal I$ denote the set of edge labels, 
corresponding to the set of simple objects of $\mathcal C$.
A boundary configuration is then specified by assigning a simple object label 
$q_i \in \mathcal{I}$ to each link intersected by the entanglement cut,
such that $\boldsymbol q=(q_1,\ldots,q_L)\in\mathcal I^L$, as illustrated in Fig.~\ref{fig:bipartition}(a). 

We label the distinct quantum dimensions by $d_0,\ldots,d_{N_d}$, with $d_0=1$ and $d_r>1$ for $r=1,\ldots,N_d$,
where $N_d$ is the number of distinct quantum dimensions greater than one.  
For each quantum dimension $d_r$, we define the number of boundary labels with that quantum dimension as
\begin{equation}
  n_r(\bm{q}) := \#\{i \mid d_{q_i}=d_r\},
\end{equation}
and the corresponding occupation number vector as 
\begin{equation}
  \bm{n}(\bm{q})=(n_0(\bm{q}),\ldots,n_{N_d}(\bm{q})).
\end{equation}
Thus, $\bm{n}(\bm{q})$ records the number of boundary labels with each distinct quantum dimension, 
without distinguishing labels that share the same quantum dimension. 
The occupation numbers satisfy 
$\sum_{r=0}^{N_d} n_r(\bm{q})=L$.
The modular energy depends on the boundary configuration
only through these occupation numbers and is given by~\cite{levinDetectingTopologicalOrder2006,flammiaTopologicalEntanglementRenyi2009}
\begin{equation}
  E(\bm{n})=(L-1)\log\mathcal D^2-\sum_{r=1}^{N_d} n_r \log d_{r},
  \label{eq:fixed-point-energy}
\end{equation}
where $\mathcal{D}^2=\sum_{i\in\mathcal{I}} d_{i}^2$ is the squared total quantum dimension of the input category.

For a given boundary configuration, only fusion channels in which the boundary labels $q_1, \ldots, q_L$ fuse to the vacuum are allowed. 
Each admissible fusion channel corresponds to a Schmidt state with the same eigenvalue~\cite{flammiaTopologicalEntanglementRenyi2009}.  
Thus, the degeneracy and the weighted modular-energy distribution for each occupation number vector are given by
\begin{equation}
  \widetilde{g}(\bm{n})=\sum_{\bm{q}\in\mathcal I^L, \bm{n}(\bm{q})=\bm{n}} N_{q_1\cdots q_L}^{0}
  \label{eq:lw-degeneracy-occupation}
\end{equation}
and
\begin{equation}
  \widetilde{W}(\bm{n})=\widetilde{g}(\bm{n})e^{-E(\bm{n})},
  \label{eq:lw-degeneracy-occupation-weight}
\end{equation} 
respectively, where $N_{q_1\cdots q_L}^{0}$ is 
the multiplicity of the vacuum in the fusion product $q_1\otimes\cdots\otimes q_L$, 
as shown in the fusion diagram in Fig.~\ref{fig:bipartition}(b).  

Distinct occupation number vectors can give rise to the same modular energy,
and thus $\bm{n}$ and $E$ are not necessarily in one-to-one correspondence.
We therefore use tildes to distinguish the degeneracy and weighted modular-energy distribution 
for an occupation number vector $\bm{n}$ from those for the modular energy, $g(E)$ and $W(E)$. 
The latter are obtained by summing over all occupation number vectors with the same modular energy as
\begin{align}
  g(E)&=\sum_{\bm{n}:E(\bm{n})=E}\widetilde{g}(\bm{n}), \label{eq:lw-degeneracy} \\
  W(E)&=\sum_{\bm{n}:E(\bm{n})=E}\widetilde{W}(\bm{n}).
  \label{eq:lw-degeneracy-energy-weight}
\end{align}
These expressions reveal how two types of algebraic data determine
the entanglement spectrum of the Levin--Wen ground states:
the quantum dimensions determine the possible modular energies, 
while the vacuum-fusion multiplicities determine which occupation number vectors carry nonzero weight.

\subsection{Trivial modular Krylov dynamics in pointed fusion categories}
\label{sec:pointed-fusion-categories}

Equation~\eqref{eq:fixed-point-energy} shows that, for $L\geq2$,
the modular energy is independent of the boundary configuration $\boldsymbol q$ if and only if all simple objects have unit quantum dimension, $d_i=1$.
Fusion categories satisfying this condition are called pointed. 
Every pointed fusion category is equivalent to a twisted group category $\operatorname{Vec}_G^\omega$ specified by a finite group $G$ and a cohomology class $[\omega]\in H^3(G,U(1))$~\cite{etingofFusionCategories2005a}.
After grouping the degeneracy, the weighted modular-energy distribution is concentrated at a single modular energy, 
and thus its second cumulant vanishes, $\kappa_2=0$.  
From Eq.~\eqref{eq:b1}, it follows that the first hopping amplitude on the Krylov chain vanishes, $b_1^2=\kappa_2=0$, 
and hence the modular spread complexity vanishes identically:
\begin{equation}
  C(s)=0.
  \label{eq:pointed-zero}
\end{equation}

The vanishing of $C(s)$ does not imply that the bulk anyons are Abelian. 
For $\mathcal{C}=\operatorname{Vec}_G^\omega$, the bulk anyon theory is
\begin{equation}
  Z(\operatorname{Vec}_G^\omega) \simeq \operatorname{Rep}(D^\omega(G)),
\end{equation}
where $D^\omega(G)$ is the twisted quantum double of $G$, which reduces to the ordinary quantum double $D(G)$ in the untwisted case $[\omega] = 0$~\cite{dijkgraafQuasiHopeAlgebras1991}.
This is the anyon theory of the $(2+1)$-dimensional
Dijkgraaf--Witten gauge theory specified by $(G,[\omega])$~\cite{dijkgraafOperatorAlgebraOrbifold1989,dijkgraafTopologicalGaugeTheories1990},
and is realized by the twisted quantum double model~\cite{huTwistedQuantumDouble2013}.
Its simple objects are labeled by pairs $([g],\rho)$,
where $[g]$ is a conjugacy class of $G$ and $\rho$ is an irreducible projective
representation of the centralizer $C_G(g)= \{ h \in G \mid hg = gh \}$, with its factor set determined by $\omega$.
The corresponding quantum dimension is given by~\cite{dijkgraafQuasiHopeAlgebras1991,naiduFusionSubcategoriesRepresentation2009}
\begin{equation}
  d_{([g],\rho)}=|[g]|\dim\rho.
\end{equation}
Therefore, the Drinfeld center is pointed only if $G$ is
Abelian and all irreducible projective representations arising from
$\omega$ are one-dimensional. 
In the untwisted case with $[\omega]=0$, 
this condition reduces to $G$ being Abelian. 
For a nontrivial twist with $[\omega] \neq 0$, however, 
even an Abelian group can give rise to non-Abelian anyons.

Distinct fusion categories can give rise to equivalent Drinfeld centers, 
and hence define the same bulk topological order.
Such input fusion categories are referred to as Morita equivalent~\cite{mugerSubfactorsCategoriesTopology2003,kitaevModelsGappedBoundaries2012,lootensMappingMoritaequivalentStringnet2022}.
The modular spread complexity is therefore not Morita invariant 
and can distinguish certain Morita-equivalent input categories.
This dependence is natural because the full entanglement spectrum generally depends on microscopic details and is not determined solely by the bulk topological order.
For example, for a non-Abelian finite group $G$, the categories
$\mathrm{Vec}_G$ and $\mathrm{Rep}(G)$ are Morita equivalent and share
the same Drinfeld center $\mathrm{Rep}(D(G))$. 
Nevertheless, $\mathrm{Vec}_G$ is pointed and gives $C(s)=0$, whereas
$\mathrm{Rep}(G)$ contains higher-dimensional simple objects and
exhibits nontrivial modular spread complexity for $L\geq2$.
From the viewpoint of the topologically ordered phases, this dependence  
reflects the choice of string-net presentation and the associated entanglement spectrum.

\subsection{Nontrivial modular Krylov dynamics}
\label{sec:non-pointed-fusion-categories}

Non-pointedness of the input fusion category is sufficient to make the modular Krylov dynamics nontrivial,
provided the entanglement cut has at least two boundary links.  
Indeed, a non-pointed fusion category contains at least one noninvertible simple object $x$, 
whose quantum dimension is greater than one, $d_x>1$.  
Let $\bar x$ denote its dual, which is the unique simple object 
such that $x\otimes\bar x$ contains the vacuum with multiplicity one, $N^0_{x\bar{x}}=1$.
The two label configurations on the boundary $(1,1,\ldots,1)$ and $(x,\bar x,1,\ldots,1)$ 
both admit fusion channels to the vacuum. 
Let $\bm{n}^{(0)}$ and $\bm{n}^{(x)}$ denote their respective occupation number vectors.
Their modular energies differ by
\begin{equation}
  E(\bm{n}^{(0)})-E(\bm{n}^{(x)})=2\log d_x>0.
  \label{eq:nonabelian-guaranteed-frequency}
\end{equation}
The weighted modular-energy distribution consequently contains at least two support points.  
Its second cumulant is therefore nonzero, 
and the first hopping amplitude on the Krylov chain is strictly positive. 
Hence, the modular spread complexity is not identically zero.

Having established the existence of nontrivial dynamics,
we now express its frequency components in terms of
pairs of occupation number vectors. 
We regard these integer-valued vectors as points on a \mbox{$(N_d+1)$}-dimensional occupation lattice.
For a fixed boundary length $L$, the occupation number vectors
introduced in Sec.~\ref{sec:fixed-point-entanglement-spectrum}
belong to
\begin{equation}
  \mathcal{N}_L := \left\{\bm{n}\in\mathbb Z_{\geq0}^{N_d+1} \,\middle|\, \sum_{i=0}^{N_d} n_i=L\right\}.
\end{equation}
At this stage, $\mathcal{N}_L$ includes all nonnegative occupation number vectors 
with total occupation $L$, irrespective of the vacuum-fusion constraint.
We assign the weight $\widetilde{W}(\bm{n})$ to each lattice point $\bm{n} \in \mathcal{N}_L$.
As $e^{-E(\bm{n})}>0$,
this weight is nonzero if and only if $\widetilde{g}(\bm n)$ defined in Eq.~\eqref{eq:lw-degeneracy-occupation} is nonzero. 
The modular spread complexity can be evaluated 
directly from the occupation weights and the orthogonal polynomials as
\begin{align}
  C(s) &= \sum_{\bm{n},\bm{n}^\prime \in \mathcal{N}_L} \widetilde{W}(\bm{n}) \widetilde{W}(\bm{n}^\prime) \nonumber \\ 
  &\, \times\left( \sum_{m\geq0} m P_m(E(\bm{n})) P_m(E(\bm{n}^\prime)) \right) e^{-is[E(\bm{n})-E(\bm{n}^\prime)]}.
  \label{eq:modular-spread-complexity-occupation}
\end{align}
This expression does not require distinct occupation number vectors 
to have distinct modular energies. 
Contributions from the occupation number vectors with the same modular energy are automatically combined in the double sum.
Let $\bm{p}=\bm{n}^\prime-\bm{n}$ denote the displacement between two occupation number vectors.
Since both vectors belong to $\mathcal N_L$,
the displacement satisfies $\sum_{r=0}^{N_d} p_r=0$.
From Eq.~\eqref{eq:fixed-point-energy}, the oscillation frequency associated with $\bm{p}$ is expressed as
\begin{equation}
  \omega(\bm{p}) := E(\bm{n})-E(\bm{n}^\prime) = \sum_{r=1}^{N_d} p_r \log d_r.
  \label{eq:frequency-displacement}
\end{equation}
Because the frequencies are integer linear combinations of $\log d_r$, 
multiplicative relations among the quantum dimensions become additive relations among their logarithms. 
Consequently, distinct displacements $\bm{p}$ and $\bm{p}^\prime$ can yield
the same frequency, $\omega(\bm{p})=\omega(\bm{p}^\prime)$.
Keeping these identifications in mind, we reorganize the sum in Eq.~\eqref{eq:modular-spread-complexity-occupation} 
by frequency and thereby obtain
\begin{equation}
  C(s) = \sum_{\omega} \widetilde{C}(\omega) e^{-is\omega},
  \label{eq:modular-spread-complexity-occupation-fourier}
\end{equation}
where the Fourier coefficient at the frequency $\omega$ is given by
\begin{align}
  \widetilde{C}(\omega) &= \sum_{\bm{p}: \omega(\bm{p})=\omega} \sum_{\substack{\bm{n}\in\mathcal N_L\\\bm{n}+\bm{p}\in\mathcal N_L}} \widetilde{W}(\bm{n}) \widetilde{W}(\bm{n}+\bm{p}) \nonumber \\
  & \qquad \times \left( \sum_{m\geq0} m P_m(E(\bm{n})) P_m(E(\bm{n}+\bm{p})) \right).
  \label{eq:modular-spread-complexity-occupation-fourier-component}
\end{align}

Equation~\eqref{eq:frequency-displacement} shows that the candidate frequencies belong to 
the additive group generated by the logarithms of the distinct quantum dimensions:
\begin{equation}
  \Lambda_d :=\operatorname{span}_{\mathbb Z} \{\log d_r \mid r=1,\ldots,N_d\}.
  \label{eq:quantum-dimension-frequency-group}
\end{equation}
For a fixed boundary length $L$, however, only a finite subset of this group 
can be generated by displacements between two occupation number vectors in $\mathcal{N}_L$ as
\begin{equation}
  \widetilde{\Omega}_L := \left\{ \omega(\bm{n}^\prime-\bm{n}) \mid \bm{n},\bm{n}^\prime \in \mathcal{N}_L\right\}.
  \label{eq:kinematic-frequency-support}
\end{equation}
This restriction does not guarantee that all frequencies in $\widetilde{\Omega}_L$ appear in the modular spread complexity.
The Fourier coefficient in Eq.~\eqref{eq:modular-spread-complexity-occupation-fourier-component} 
can vanish even for frequencies in $\widetilde{\Omega}_L$.

For a given displacement $\bm{p}$, the corresponding contribution becomes zero
if $\widetilde g(\bm{n})\widetilde g(\bm{n}+\bm{p})=0$
for every $\bm{n}$ such that $\bm{n},\bm{n}+\bm{p}\in\mathcal{N}_L$.
The vacuum fusion constraint can therefore 
eliminate a displacement by excluding one or both of its endpoint 
occupation number vectors from the support of $\widetilde{W}$.
The elimination of a single displacement
does not, however, imply the absence of the corresponding frequency
because other displacements may yield the same frequency.
A frequency is excluded by vacuum fusion only if no pair
of nonzero-weight occupation vectors produces it.
Imposing the vacuum fusion constraint therefore restricts the candidate frequencies to 
\begin{equation}
  \Omega_L :=\left\{ \omega(\bm{n}^\prime -\bm{n}) \mid \bm{n},\bm{n}^\prime \in \mathcal{N}_L,\; \widetilde{g}(\bm{n})\widetilde{g}(\bm{n}^\prime)>0 \right\}.
  \label{eq:actual-frequency-support}
\end{equation}
These sets satisfy
\begin{equation}
  \Omega_L\subseteq\widetilde\Omega_L\subseteq\Lambda_d.
  \label{eq:frequency-support-inclusions}
\end{equation}
We refer to the exclusion of frequencies in
$\widetilde\Omega_L\setminus\Omega_L$
as fusion-induced frequency extinction.
This mechanism is distinct from cancellations at the level of the Fourier coefficient, 
which may occur even for $\omega\in\Omega_L$.
Our analysis therefore begins by determining the support of $\widetilde{g}(\bm{n})$.
In the next section, we derive necessary conditions for vacuum fusion 
and examine how they constrain the allowed displacements
and their associated frequencies for WZW input categories.

\section{Extinction rules}
\label{sec:extinction-rule}

In this section, we analyze extinction rules for WZW input categories 
associated with an untwisted affine Lie algebra 
$\widehat{\mathfrak{g}}$ at a fixed positive integer level $k$, denoted as 
$\widehat{\mathfrak{g}}_k$~\cite{wittenQuantumFieldTheory1989,mooreClassicalQuantumConformal1989}.
The simple objects of these categories correspond to integrable highest-weight representations of $\widehat{\mathfrak{g}}$ 
and are labeled by dominant integral weights $\lambda$ of the underlying simple
Lie algebra $\mathfrak g$ satisfying the level-$k$ integrability condition.
We therefore denote the edge labels by $\lambda$ rather than $q$.

We begin by deriving necessary conditions for $\widetilde{g}(\bm{n})>0$.
Since $\widetilde{g}(\bm{n})$ is a sum of nonnegative vacuum-fusion multiplicities, 
it is nonzero if and only if at least one boundary-label configuration 
with occupation number vector $\bm{n}$ can fuse to the vacuum.
For WZW categories, a necessary condition for vacuum fusion is supplied 
by the congruence group $G=P/Q$ of the underlying simple Lie algebra $\mathfrak{g}$,
where $P$ and $Q$ are the weight and root lattices, respectively.
Each simple object $\lambda$ carries a congruence charge $c(\lambda)\in G$, 
which labels the congruence class of $\lambda$ modulo the root lattice, 
and the fusion multiplicities are subject to the charge conservation~\cite{difrancescoConformalFieldTheory1997}.
As the tensor unit has trivial charge,
the necessary condition for vacuum fusion is given by
\begin{equation}
  N_{\lambda_1\cdots\lambda_L}^{0}>0
  \quad\Longrightarrow\quad
  \sum_{i=1}^{L}c(\lambda_i)=0
  \quad\text{in }G.
  \label{eq:congruence-conservation}
\end{equation}
This condition applies to individual label configurations,
whereas an occupation number vector $\bm{n}$ retains only their quantum dimensions.
Thus, different labels with the same quantum dimension may carry different congruence charges, 
and a nonzero total charge for one boundary label configuration
is not sufficient to conclude that $\widetilde{g}(\bm{n})=0$, 
since another configuration with the same occupation number vector may have trivial total charge.
We therefore examine which charge constraints can be 
expressed solely in terms of the occupation numbers. 
By successively translating charge constraints from occupation number vectors 
to modular-energy levels and then to their differences, 
we derive sufficient conditions for the absence of frequencies, 
or equivalently, necessary conditions for their survival.

We first consider charge variations within simple-current orbits 
in Sec.~\ref{sec:simple-current-screening}. 
Section~\ref{sec:equal-d-screening} then considers charge differences
between distinct orbits sharing the same quantum dimension.
These two steps yield a necessary charge condition on the support of $\widetilde{g}(\bm{n})$.
In Sec.~\ref{sec:dimension-reduction}, we investigate how multiplicative relations 
among quantum dimensions 
translate this condition into a constraint on modular-energy levels. 
Finally, in Sec.~\ref{sec:exact-support}, we derive the resulting 
extinction rules for the frequency components and 
distinguish fusion-induced frequency extinction from possible cancellations involving the Lanczos kernel.

\subsection{Simple-current screening}
\label{sec:simple-current-screening}

\begin{figure}[t]
  \hypertarget{fig:orbit}{}
  \includegraphics[width=\columnwidth]{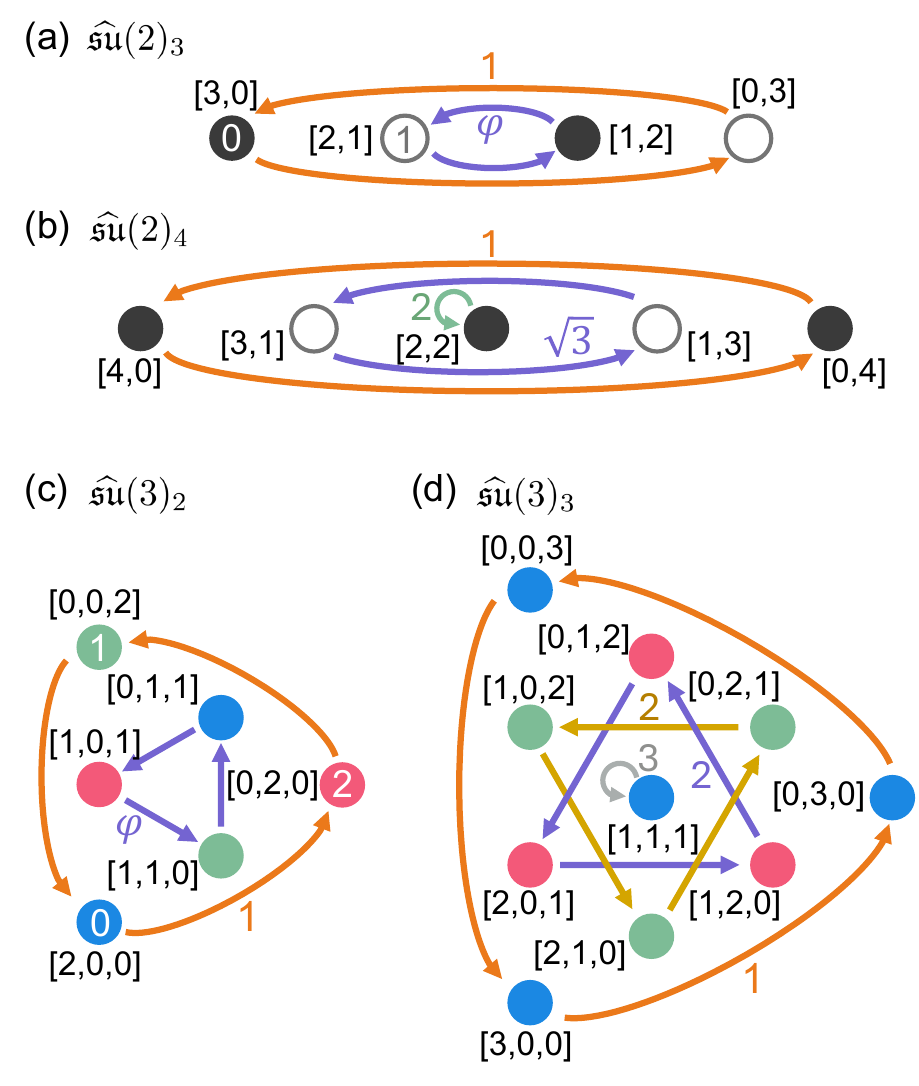}
  \caption{\label{fig:orbit} 
  Schematic illustration of the simple-current orbits for (a) $\widehat{\mathfrak{su}}(2)_3$, (b) $\widehat{\mathfrak{su}}(2)_4$,
  (c) $\widehat{\mathfrak{su}}(3)_2$, and (d) $\widehat{\mathfrak{su}}(3)_3$.
  Each circle represents an integrable highest-weight representation, 
  and its color indicates the corresponding congruence class, 
  whose congruence charge is indicated by the number inside the circle.
  A set of numbers in brackets indicates the affine Dynkin labels of each representation.
  The arrows indicate the action of a simple current on the representations, 
  and the number beside the arrow indicates the quantum dimension of the corresponding orbit.
  }
\end{figure}

Simple currents provide a systematic way to change
congruence charges without changing the occupation number vector.
In this section, we introduce the necessary tools for irreducible representations of affine Lie algebras, 
and consider which constraints on the occupation number vector
remain after simple-current replacements.

In the representation theory of affine Lie algebras, integrable highest-weight representations are 
specified by their affine Dynkin labels $\lambda=[\lambda_0,\lambda_1,\ldots,\lambda_r]$, 
which are nonnegative integers satisfying the level-$k$ integrability condition~\cite{difrancescoConformalFieldTheory1997},
\begin{equation}
  \sum_{i=0}^{r}a_i^\vee\lambda_i=k,
  \label{eq:affine-dynkin-labels-general}
\end{equation}
where $a_i^\vee$ are the comarks and $r$ denotes the rank of the underlying finite-dimensional Lie algebra $\mathfrak{g}$.
The congruence charge of $\lambda$ is given by
\begin{equation}
  c(\lambda)=\sum_{i=0}^{r}\lambda_i v_i \quad\text{in }G,
  \label{eq:congruence-charge-general}
\end{equation}
where $v_0=0$ and $v_i$ is the congruence class of the
$i$th fundamental weight of $\mathfrak{g}$ for $i\geq1$.
For the $D_{2\ell}$ series, the charge takes values in
$\mathbb Z_2\times\mathbb Z_2$, with addition performed componentwise.

A simple current is an invertible simple object $J$,
whose fusion with any simple object $\lambda$ yields
a single simple object, denoted by $J\lambda$~\cite{schellekensSimpleCurrentsModular1990}.
Since $d_J=1$, multiplicativity of quantum dimensions gives
\begin{equation}
  d_{J\lambda}=d_\lambda.
  \label{eq:simple-current-preserves-d}
\end{equation}
Charge conservation gives
\begin{equation}
  c(J\lambda)=c(J)+c(\lambda)
  \quad\text{in }G.
\end{equation}
Thus, replacing a boundary label $\lambda$ by $J\lambda$
leaves the occupation number vector unchanged but shifts the total
congruence charge by $c(J)$.
Let $\mathcal{J}$ denote the group of simple currents. 
The subgroup of charge shifts generated by the simple-current action is
\begin{equation}
  H_{\mathrm{orb}}=c(\mathcal J)\subseteq G,
\end{equation}
and the residual congruence group is
\begin{equation}
  \widetilde{G}_{\mathrm{sc}}=G/H_{\mathrm{orb}}.
\end{equation}
Within a simple-current orbit, congruence charges differ by elements of $H_{\mathrm{orb}}$.
Therefore, their classes in $G/H_{\mathrm{orb}}$ retain only the charge information that is invariant
under replacements within simple-current orbits.
If $\widetilde{G}_{\mathrm{sc}}$ is trivial, any boundary configuration
can be made charge neutral by suitable simple-current replacement
without changing its occupation number vector.
In this case, charge conservation alone excludes no occupation number vector.
This does not, however, imply that every occupation number vector has
nonzero vacuum-fusion degeneracy.

As a concrete example, we consider $\widehat{\mathfrak{su}}(n)_{k}$ with $n\geq2$ and $k\geq1$.  
Its congruence group is $G=\mathbb Z_n$, $a_i^\vee=1$ for all $i$, and $v=(0,1,2,\ldots,n-1)$.
Owing to the cyclic symmetry of the affine Dynkin diagram,
the simple-current group is $\mathcal J\cong\mathbb Z_n$.
This group is generated by the simple current $J_0$, 
whose action on the affine Dynkin labels of $\lambda$ is given by the cyclic permutation:
\begin{equation}
  J_0[\lambda_0,\lambda_1,\ldots,\lambda_{n-1}]=[\lambda_{n-1},\lambda_0,\ldots,\lambda_{n-2}].
  \label{eq:affine-rotation}
\end{equation}
Using Eqs.~\eqref{eq:affine-dynkin-labels-general} and \eqref{eq:congruence-charge-general},
we obtain
\begin{equation}
  c(J_0\lambda)-c(\lambda)=k \pmod n,
\end{equation}
and hence
\begin{equation}
  c(J_0)=k \pmod n.
  \label{eq:simple-current-charge-shift}
\end{equation}
Thus, replacing the boundary label $\lambda$ by $J_0\lambda$ leaves the occupation number vector unchanged 
but shifts the total congruence charge by $k$ modulo $n$.
Simple-current orbits and their associated quantum dimensions for several $\widehat{\mathfrak{su}}(n)_{k}$ WZW categories are explicitly illustrated in Fig.~\ref{fig:orbit}.
By successively applying $J_0$, we can shift the total congruence charge by any integer multiple of $k$ modulo $n$.
Explicitly,
\begin{equation}
  c(\mathcal{J})=\langle k\rangle := \{pk \pmod n \mid p\in\mathbb Z\}\subseteq\mathbb Z_n,
\end{equation}
where $\langle k\rangle$ denotes the subgroup of $\mathbb Z_n$ generated by $k$.
After this simple-current screening, the residual congruence group is
\begin{equation}
  \widetilde{G}_{\rm{sc}}=\mathbb Z_n/\langle k\rangle\cong\mathbb Z_{\gcd(n,k)}.
  \label{eq:gcd-group}
\end{equation}
Indeed, $\langle k\rangle$ has order $n/\gcd(n,k)$.  
Thus, simple-current screening completely removes the
congruence constraint when $n$ and $k$ are coprime,
whereas a residual $\mathbb Z_{\gcd(n,k)}$ charge remains
otherwise.
We next determine which residual charges can be assigned consistently to quantum-dimension classes.

\subsection{Screening between distinct simple-current orbits with equal quantum dimensions}
\label{sec:equal-d-screening}

Simple-current screening removes charge differences within each simple-current orbit. 
However, distinct simple-current orbits may share the same quantum dimension, 
allowing further charge screening without changing the occupation number vector.
For each distinct quantum dimension $d_r \, (r=0,1,\ldots,N_d)$, 
we define the set of simple objects sharing that dimension 
and the corresponding set of residual congruence charges as
\begin{equation}
  \mathcal Q_r=\{\lambda \in \mathcal{I} \mid d_\lambda=d_r\},
\end{equation}
and
\begin{equation}
  S_r=\{\bar c(\lambda)\in \widetilde{G}_{\rm{sc}}\mid\lambda\in\mathcal Q_r\},
  \label{eq:dimension-charge-class}
\end{equation}
respectively, where $\bar{c}$ denotes the congruence charge projected onto $\widetilde{G}_{\rm{sc}}$.  
If all objects in $\mathcal Q_r$ belong to a single simple-current orbit, 
they have the same residual charge in $\widetilde{G}_{\rm{sc}}$,
so $S_r$ is a singleton.
Additional screening can occur only when $\mathcal{Q}_r$ contains objects with distinct residual charges.

Replacing $\lambda$ by $\mu$ within $\mathcal Q_r$
preserves the occupation number vector but changes the residual
charge by \mbox{$\bar{c}(\mu)-\bar{c}(\lambda)$}.
For each quantum-dimension class, these differences generate
the subgroup
\begin{equation}
  H_{{\rm eq},r}:=\left\langle s'-s \,\middle|\, s,s'\in S_r\right\rangle,
\end{equation}
where $\langle X\rangle$ denotes the subgroup generated by $X$.
As vacuum fusion constrains only the total charge,
charge changes within one quantum-dimension class can compensate for those within another.
To assign residual charges to all quantum-dimension classes in a common group, 
we identify the charge differences generated by every class.
Combining these subgroups over all quantum-dimension classes,
we define
\begin{align}
  H_{\rm eq}&:=\left\langle\bigcup_{r=0}^{N_d} H_{{\rm eq},r}\right\rangle, \\
  G_{\rm{sc}}&:=\widetilde{G}_{\rm{sc}}/H_{\rm eq}.
\end{align}
Thus, $G_{\mathrm{sc}}$ retains only the charge information determined by the quantum-dimension class.
All objects in $\mathcal Q_r$ have the same charge
in $G_{\rm{sc}}$, which we denote by $q_r$.
For an occupation number vector $\bm{n}=(n_0,n_1,\ldots,n_{N_d})$,
charge conservation then gives the necessary condition
\begin{equation}
  \widetilde{g}(\bm{n})>0 \quad\Longrightarrow\quad \sum_{r=0}^{N_d} n_r q_r=0 \quad\text{in }G_{\rm sc}.
  \label{eq:congruence-conservation-dimension-class}
\end{equation}
The class $d_0=1$ has trivial charge, $q_0=0$.
Any occupation number vector violating this condition therefore
has vanishing $\widetilde{g}(\bm{n})$.
Conversely, satisfying Eq.~\eqref{eq:congruence-conservation-dimension-class} does not guarantee nonzero $\widetilde{g}(\bm{n})$,
because charge conservation itself is not sufficient for vacuum fusion.

Conjugate representations provide a general source of equal quantum-dimension screening.
For every highest-weight $\lambda$, its conjugate $\lambda^*$ shares 
the same quantum dimension $d_{\lambda^*}=d_\lambda$ and satisfies~\cite{difrancescoConformalFieldTheory1997}
\begin{equation}
  \bar{c}(\lambda^*)=-\bar{c}(\lambda) \quad \text{in } \widetilde{G}_{\rm{sc}}.
\end{equation}
Thus, $\lambda$ and $\lambda^*$ belong to the same quantum-dimension class, 
while their residual charges differ by $\pm2\bar{c}(\lambda)$.
The sign is immaterial because either choice generates the same subgroup.
The subgroup
\begin{equation}
  H_{\rm{conj}}:=\left\langle 2\bar{c}(\lambda) \mid \lambda \in \mathcal{I} \right\rangle \subseteq H_{\rm{eq}}
  \label{eq:conjugation-screening-subgroup}
\end{equation}
is therefore screened by replacements within quantum-dimension classes.
Consequently, conjugation produces additional screening beyond that generated by simple currents
whenever $\bar c(\lambda^*)\neq\bar c(\lambda)$ in $\widetilde{G}_{\rm{sc}}$.
In that case, the two objects $\lambda$ and $\lambda^*$ necessarily belong to distinct
simple-current orbits.

For $\widehat{\mathfrak{su}}(n)_k$, this observation gives a particularly strong restriction.
Writing $g=\gcd(n,k)$, simple-current screening leaves
$\widetilde{G}_{\rm sc}\cong\mathbb Z_g$.
The representation $\Lambda_1$, with affine Dynkin labels $[k-1, 1, 0, 0, \ldots, 0]$, is integrable
at every level $k\geq1$ and has residual charge $\bar{c}(\Lambda_1)=1 \pmod g$.
Therefore, $H_{\rm{conj}}=2\mathbb{Z}_g$ and
\begin{equation}
  \widetilde{G}_{\rm{sc}}/H_{\rm{conj}} \cong\mathbb Z_{\gcd(g,2)} =\mathbb Z_{\gcd(n,k,2)}.
  \label{eq:su-conjugation-screening}
\end{equation}
Since $H_{\rm conj}\subseteq H_{\rm eq}$,
the final residual group $G_{\rm sc}$ is a quotient of
$\mathbb Z_{\gcd(n,k,2)}$.
Thus, $G_{\rm sc}$ is trivial whenever either $n$ or $k$ is odd, 
whereas at most a $\mathbb Z_2$ charge remains
when both are even.

The $\widehat{\mathfrak{su}}(3)_3$ representation category shown in Fig.~\ref{fig:orbit}(d) 
illustrates this screening mechanism.
As discussed in Sec.~\ref{sec:simple-current-screening}, 
the residual charge group after simple-current screening is $\widetilde{G}_{\mathrm{sc}} \cong \mathbb{Z}_{\gcd(3,3)}=\mathbb{Z}_3$.
This category has four simple-current orbits:
one with quantum dimension $d_0=1$, two with quantum dimension
$d_1=2$, and one with quantum dimension $d_2=3$.
These orbits are illustrated by the orange, yellow, purple, and gray arrows, respectively, in Fig.~\ref{fig:orbit}(d).
The two orbits with $d_1=2$ are exchanged by charge conjugation
and carry residual charges $1$ and $2$ in $\mathbb Z_3$,
giving $S_1=\{1,2\}\subset\mathbb Z_3$.
The subgroup generated by the differences of these charges is
\begin{equation}
  H_{\rm{eq},1}=\langle 2-1 \rangle=\mathbb Z_3.
\end{equation}
Hence $H_{\rm eq}=\mathbb Z_3$ and the residual congruence group is trivial, $G_{\rm sc}=\{0\}$.
This is consistent with Eq.~\eqref{eq:su-conjugation-screening}, as $\mathbb{Z}_{\gcd(3,3,2)}=\{0\}$.
Thus, the projected charge-conservation condition in Eq.~\eqref{eq:congruence-conservation-dimension-class} 
excludes no occupation number vector in this example.
In the next section, we translate this occupation-number constraint into a constraint on modular-energy levels.

\subsection{Multiplicative relations and modular-energy support}
\label{sec:dimension-reduction}

\begin{figure}[t]
  \hypertarget{fig:lattice}{}
  \includegraphics[width=0.9\columnwidth]{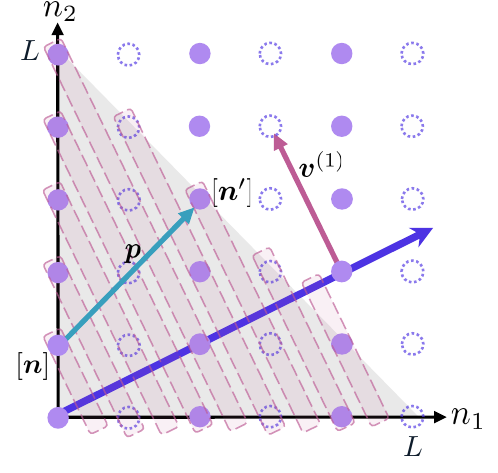}
  \caption{\label{fig:lattice} 
  Schematic illustration of an occupation lattice and modular-energy equivalence classes
  for a simple choice $(d_0=1, d_1=a^2, d_2=a>1)$, $G_{\rm{sc}}=\mathbb{Z}_2$, and $(q_0=0, q_1=1, q_2=0)$.
  The coordinates are $(n_1,n_2)$, with $n_0=L-n_1-n_2$;
  the shaded triangular region represents the allowed domain $\mathcal{N}_L$.
  Filled purple and open circles indicate occupation number vectors
  satisfying and violating the charge constraint in $G_{\rm{sc}}$, respectively.
  The blue arrow indicates the modular-energy axis.
  The multiplicative relation $d_1^{-1}d_2^2=1$ gives the relation lattice $\mathcal{R}_d = \langle \bm{v}^{(1)} \rangle$,  
  where the basis vector $\bm{v}^{(1)}=(-1,-1,2)$ is shown as the pink arrow, 
  and the dashed pink boxes indicate the equivalence classes $[\bm{n}]$.
  The charge change associated with the basis vector is $\delta_1=1$ in $G_{\rm{sc}}$, 
  so the quotient group is trivial: $G_E = \mathbb{Z}_2/\langle \delta_1 \rangle = \{0\}$.
  Indeed, all equivalence classes contain filled purple circles, so the charge constraint does not exclude any modular-energy level.
  The green arrow presents one of the displacements $\bm{p}=\bm{n}^\prime-\bm{n}$.
}
\end{figure}

The preceding analysis gives a necessary condition for
an occupation number vector to have nonzero $\widetilde{g}(\bm{n})$.
The absence of an occupation number vector does not, however, necessarily
imply the absence of the corresponding modular-energy level, because distinct
occupation number vectors can yield the same modular energy.
In this section, we examine how multiplicative relations among quantum
dimensions identify such vectors and affect the constraints
on the modular-energy spectrum.

For occupation number vectors $\bm{n},\bm{n}+\bm{v} \in\mathcal{N}_L$, 
Eq.~\eqref{eq:fixed-point-energy} implies that the corresponding 
modular energy $E(\bm{n})$ and \mbox{$E(\bm{n}+\bm{v})$} are equal if and only if
\begin{equation}
  \prod_{r=1}^{N_d}d_r^{v_r}=1.
\end{equation}
Since the boundary length is fixed, the displacement also satisfies $\sum_{r=0}^{N_d}v_r=0$.
We define the relation lattice $\mathcal{R}_d$, 
consisting of integer displacements that preserve
both the boundary length and the modular energy, as
\begin{equation}
  \mathcal{R}_d:=\left\{ \bm{v}\in\mathbb Z^{N_d+1} \,\middle|\, 
  \sum_{r=0}^{N_d} v_r=0,\; \prod_{r=1}^{N_d}d_r^{v_r}=1 \right\}.
\end{equation}
Thus, $\mathcal{R}_d$ groups occupation number vectors that correspond to the same modular energy.
Let $\{\bm{v}^{(i)}\}_{i=1,...,s}$ denote an integer basis of $\mathcal{R}_d$, 
where $s$ is the rank of the relation lattice.
Then $\mathcal{R}_d$ is spanned by this basis as
\begin{equation}
  \mathcal{R}_d = \left\{\sum_{i=1}^s m_i \bm{v}^{(i)} \,\middle|\,m_i \in \mathbb{Z} \right\}.
\end{equation}
For $\bm{n},\bm{n}^\prime \in\mathcal{N}_L$, we define the equivalence relation as
\begin{equation}
  \bm{n} \sim \bm{n}^\prime \quad\Longleftrightarrow\quad \bm{n}^\prime -\bm{n}\in\mathcal{R}_d.
\end{equation}
By construction, this condition is equivalent to $E(\bm{n}^\prime)=E(\bm{n})$.
The equivalence class of $\bm{n}$ is 
\begin{equation}
  [\bm{n}] =(\bm{n}+\mathcal{R}_d)\cap\mathcal N_L.
  \label{eq:modular-energy-equivalence-class}
\end{equation}
The equivalence classes in $\mathcal{N}_L/{\sim}$ are therefore in
one-to-one correspondence with the distinct candidate modular energies, 
before the vacuum-fusion constraint is imposed.
Let $E([\bm{n}])$ denote the common modular energy of the class $[\bm{n}]$.
Its degeneracy is
\begin{equation}
  g(E([\bm{n}])) =\sum_{\bm{n}^\prime \in[\bm{n}]}\widetilde{g}(\bm{n}^\prime).
\end{equation}
As every term in this sum is nonnegative, 
the modular-energy level $E([\bm{n}])$ is absent 
if and only if all occupation number vectors in $[\bm{n}]$ have zero degeneracy.

To translate the charge constraints into constraints on the modular-energy levels, 
we define the residual charge change for each basis vector $\bm{v}^{(i)}$ as 
\begin{equation}
  \delta_i := \sum_{r=0}^{N_d} v_r^{(i)} q_r \quad\text{in }G_{\rm{sc}}.
\end{equation}
As general displacements in the relation lattice are integer linear combinations of the basis vectors,
the subgroup of residual charge changes generated by the relation lattice is
\begin{equation}
  H_{\rm{rel}} := \left\langle \delta_1,\ldots,\delta_s \right\rangle \subseteq G_{\rm{sc}}.
\end{equation}
The subgroup $H_{\mathrm{rel}}$ therefore contains the charge changes that can occur between occupation number vectors representing the same modular energy.
Then, the residual charge of an equivalence class takes values in the quotient group
\begin{equation}
  G_E := G_{\rm{sc}}/H_{\rm{rel}}.
\end{equation}
Thus, $G_E$ retains only the charge information that is common to all representatives of a modular-energy equivalence class.
The subgroup $H_{\rm{rel}}$, and hence the quotient group $G_E$,
is independent of the chosen integer basis of $\mathcal{R}_d$.
We use the same notation $q_r$ for its image in $G_E$.
The residual charge of an equivalence class is then defined by
\begin{equation}
  Q([\bm{n}]) := \sum_{r=1}^{N_d} n_r q_r \quad\text{in }G_E.
\end{equation}
Here, $r=0$ is omitted as $q_0=0$.
This quantity is well-defined, that is, independent of the representative 
because the residual charge of any two vectors in $[\bm{n}]$ differs by an element of $H_{\mathrm{rel}}$.
A necessary condition for a modular-energy level to have nonzero degeneracy is therefore given by
\begin{equation}
  g(E([\bm{n}]))>0 \quad\Longrightarrow\quad Q([\bm{n}])=0 \quad\text{in }G_E.
  \label{eq:modular-energy-charge-constraint}
\end{equation}
If an equivalence class has a nonzero residual charge in $G_E$, 
none of its occupation number vectors can be charge neutral in $G_{\mathrm{sc}}$, 
and the modular-energy level is therefore absent.
The converse need not hold.
Even if $Q([\bm{n}])=0$, 
the relation-lattice displacement required to obtain a charge-neutral representative 
may take the occupation number vector outside $\mathcal N_L$, 
for example, by producing a negative component.
Moreover, charge neutrality alone does not guarantee a nonzero vacuum-fusion multiplicity.

Figure~\ref{fig:lattice} demonstrates the equivalence classes and the relation lattice 
for a simple choice of quantum dimensions and residual charges.
None of the examples illustrated in Fig.~\ref{fig:orbit} has nontrivial 
multiplicative relations among its distinct quantum dimensions, 
so the relation lattice is trivial $\mathcal{R}_d=\{\bm{0}\}$ 
and the modular-energy levels are in one-to-one correspondence with the occupation number vectors.
In Sec.~\ref{sec:su2-level6}, we will show that the $\widehat{\mathfrak{su}}(2)_6$ input category has a nontrivial relation lattice 
and use it to demonstrate the framework developed here.
Having established how occupation-lattice constraints 
translate the support of the modular-energy spectrum, we next examine how 
displacements between nonzero-weight
occupation number vectors contribute to the frequency components of modular spread complexity.

\subsection{Frequency extinction}
\label{sec:exact-support}

We have analyzed how congruence charge constraints restrict the support of
occupation number vectors and modular energies.
These constraints do not directly determine which frequencies
are absent from the modular spread complexity, 
as each frequency is given by a difference between two modular energies.
In this section, we translate the charge constraints on the 
modular-energy levels into extinction rules for the frequency components introduced in
Sec.~\ref{sec:non-pointed-fusion-categories}.

Using the equivalence classes introduced in
Sec.~\ref{sec:dimension-reduction}, the weight of a modular-energy level is
\begin{equation}
  W(E([\bm{n}])) =\sum_{\bm{n}^\prime \in[\bm{n}]}\widetilde{W}(\bm{n}^\prime).
\end{equation}
We define the set of equivalence classes with nonzero weight as
\begin{equation}
  \mathcal{S}_L :=\left\{[\bm{n}]\in\mathcal{N}_L/{\sim} \,\middle|\, W(E([\bm{n}]))>0\right\}.
\end{equation}
The charge constraint in Eq.~\eqref{eq:modular-energy-charge-constraint} provides a 
necessary condition for an equivalence class to belong to $\mathcal{S}_L$, 
while determining $\mathcal S_L$ exactly requires full vacuum-fusion multiplicities.
The frequencies allowed by vacuum fusion are therefore
\begin{equation}
  \Omega_L =\left\{ E([\bm{n}])-E([\bm{n}^\prime]) \,\middle|\, [\bm{n}],[\bm{n}^\prime]\in\mathcal{S}_L \right\},
\end{equation}
which is equivalent to Eq.~\eqref{eq:actual-frequency-support}.
A candidate frequency $\omega\in\widetilde{\Omega}_L$
is excluded by vacuum fusion if no pair of modular-energy equivalence classes
in $\mathcal{S}_L$ has energy difference $\omega$.
Removing a single energy level does not necessarily eliminate
a frequency, because another pair of classes may produce the same modular-energy difference.
Frequency extinction therefore requires 
the exclusion of all pairs of classes that produce the candidate frequency.

Charge constraints on the modular-energy levels give necessary conditions
for the existence of a pair of classes producing a given frequency.
For two classes $[\bm{n}],[\bm{n}^\prime]\in\mathcal{S}_L$,
Eq.~\eqref{eq:modular-energy-charge-constraint} gives
$Q([\bm{n}])=Q([\bm{n}^\prime])=0$ in $G_E$.
Choosing arbitrary representatives $\bm{n}$ and $\bm{n}^\prime$ of these classes and defining
$\bm{p}=\bm{n}^\prime-\bm{n}$, we obtain
\begin{equation}
  \sum_{r=1}^{N_d} p_rq_r = Q([\bm{n}^\prime])-Q([\bm{n}])=0 \quad\text{in } G_E.
  \label{eq:displacement-charge-constraint}
\end{equation}
This condition depends only on the frequency $\omega(\bm{p})$, 
not on the representatives and resulting displacements.
Indeed, if two displacements $\bm{p}$ and $\bm{p}^\prime$ produce the same frequency,
their difference belongs to $\mathcal{R}_d$. 
The corresponding charge difference therefore
belongs to $H_{\rm{rel}}$ and vanishes in $G_E$.
Consequently, if 
one displacement producing a frequency violates Eq.~\eqref{eq:displacement-charge-constraint}, 
every displacement producing the same frequency violates it, and that frequency is excluded from $\Omega_L$.
The converse need not hold.
A vanishing displacement charge does not guarantee
the existence of two nonzero-weight equivalent classes with the
required energy difference.
The finite boundary length and exact vacuum-fusion constraints may
impose additional restrictions.

Every frequency in $\Omega_L$ appears with a positive coefficient
in the modular return probability, since all contributions
from pairs of modular-energy levels are positive.
For the modular spread complexity, however, these contributions
are additionally weighted by the Lanczos kernel and may cancel. 
Consequently,
\begin{equation}
  \operatorname{supp}\widetilde C \subseteq\Omega_L\subseteq\widetilde\Omega_L,
\end{equation}
where $\operatorname{supp}\widetilde{C} := \{\omega \mid \widetilde{C}(\omega)\neq0\}$.
Fusion-induced frequency extinction refers to the exclusion of frequencies in
$\widetilde\Omega_L\setminus\Omega_L$, 
for which no pair of nonzero-weight modular-energy levels has the required modular-energy difference.
By contrast, frequencies in $\Omega_L\setminus\operatorname{supp}\widetilde C$ are 
compatible with the vacuum-fusion support but are absent from the modular spread complexity 
because of cancellations involving the Lanczos kernel.
For example, reflection symmetry of the Jacobi matrix
can force the Lanczos kernel to vanish between distinct
energy eigenstates with the same reflection parity.
Appendix~\ref{app:kernel-cancellation} illustrates this
mechanism with a three-site chain example.
Such cancellations depend on information beyond
the vacuum-fusion support.

The analysis in this section traces how charge constraints on the occupation-number support
restrict the allowed modular-energy levels and their differences.
These support constraints provide 
sufficient criteria for frequency extinction, or equivalently, 
necessary criteria for the survival of a frequency.
A comparison of complete modular Krylov dynamics therefore requires
the full weighted modular-energy distribution.

\section{Level--rank duality}
\label{sec:level-rank-krylov}

We now turn from support constraints within a given theory
to a comparison of modular Krylov dynamics across different theories.
Focusing on the $A$-series affine Lie algebras, 
namely, $\widehat{\mathfrak{su}}(n)$, we consider 
the level--rank partners $\widehat{\mathfrak{su}}(n)_k$ and $\widehat{\mathfrak{su}}(k)_n$, 
which are related by exchanging the rank and level.
We show that, for the same boundary length $L$, their weighted modular-energy distributions 
coincide up to a uniform shift of all modular energies.
Since such a shift changes only the overall phase of the modular evolution and 
leaves spreading along the Krylov chain unchanged,
the two theories exhibit identical modular spread complexity at all modular times.
Section~\ref{subsec:level-rank-relation} presents the main results on the level--rank duality 
of the modular Krylov dynamics,
followed by their detailed proofs in Sec.~\ref{subsec:level-rank-proof}.

\subsection{Level--rank invariance of modular Krylov dynamics}
\label{subsec:level-rank-relation}

We compare the modular Krylov dynamics of the ground states of the Levin--Wen model 
constructed from input categories associated with
$\widehat{\mathfrak{su}}(n)_k$ and
$\widehat{\mathfrak{su}}(k)_n$, where $n,k\geq2$,
using contractible entanglement cuts with the same boundary length $L$.
The standard level--rank correspondence pairs their
simple-current orbits through Young-diagram transposition.
It preserves quantum dimensions and relates their fusion coefficients
through appropriate simple-current 
shifts~\cite{mlawerGrouplevelDualityWZW1991,naculichGrouplevelDualityWZW1990,nakanishiLevelrankDualityWZW1992}.
Establishing a correspondence between the weighted modular-energy distributions additionally
requires summing the vacuum-fusion multiplicities over
all boundary-label configurations.

Let $W_{n,k}^{(L)}$ denote the weighted modular-energy distribution 
for the $\widehat{\mathfrak{su}}(n)_k$ input category at boundary length $L$.
Our main result is that the distributions of the two level--rank partners
coincide up to a uniform shift of all modular energies:
\begin{equation}
  W_{k,n}^{(L)}\!\left(E+\Delta_L^{(n,k)}\right) =W_{n,k}^{(L)}(E),
  \label{eq:lr-weight-invariance}
\end{equation}
where the constant energy shift is given by 
\begin{equation}
  \Delta_L^{(n,k)}=(L-1)\log\frac{k}{n}.
\end{equation}
Here, the distributions are taken to vanish outside their respective supports.
Equation~\eqref{eq:lr-weight-invariance} directly relates the Lanczos coefficients of the two theories.
A uniform energy shift of the distribution translates the arguments
of the corresponding orthogonal polynomials and shifts every diagonal
Lanczos coefficient by the same amount, 
while leaving the off-diagonal coefficients unchanged:
\begin{equation}
  a_m^{(k,n)}=a_m^{(n,k)}+\Delta_L^{(n,k)},
  \qquad
  b_m^{(k,n)}=b_m^{(n,k)}.
  \label{eq:lr-lanczos-result}
\end{equation}
The corresponding Jacobi matrices, 
which represent the effective Hamiltonian on the Krylov chains, 
therefore differ only by $\Delta_L^{(n,k)}$ times the identity.
Consequently, evolution from the initial Krylov site differs only by an overall phase, 
leaving the probability distribution along the Krylov chain unchanged. 
Recalling that the modular spread complexity measures the mean position on the Krylov chain,
we conclude that it is invariant under level--rank exchange:
\begin{equation}
  C_{k,n}^{(L)}(s)=C_{n,k}^{(L)}(s)
  \label{eq:lr-complexity-invariance}
\end{equation}
for all modular times $s$.
More generally, any quantity determined solely by the Krylov-chain probability distribution, including its variance,
also remains invariant under level--rank exchange.
Equation~\eqref{eq:lr-complexity-invariance} also implies 
that both the frequency support and the corresponding Fourier amplitudes of the modular spread complexity coincide.
In the following section, we establish
Eq.~\eqref{eq:lr-weight-invariance} using the known level--rank correspondence 
between the two WZW categories.

\subsection{Proof of level--rank relation}
\label{subsec:level-rank-proof}

In this section, we provide a detailed derivation of the level--rank relation
for the weighted modular-energy distribution given in Eq.~\eqref{eq:lr-weight-invariance}.  
To make the discussion self-contained, we briefly review the 
known level--rank duality of simple-current orbits, quantum dimensions,
and fusion coefficients 
in Sec.~\ref{subsec:level-rank-wzw}~\cite{mlawerGrouplevelDualityWZW1991,naculichGrouplevelDualityWZW1990,nakanishiLevelrankDualityWZW1992}.
Subsequently, in Sec.~\ref{subsec:lr-proof-generating-function},  
we introduce generating functions that encode the vacuum-fusion multiplicities. 
Section~\ref{subsec:lr-proof-output-sum} presents the level--rank relation of a constituent of the generating functions
and Sec.~\ref{subsec:lr-proof-generating-identity} establishes the level--rank relation of the generating functions 
by combining the results of the previous sections.
Finally, in Sec.~\ref{subsec:lr-proof-weighted-modular-energy}, we prove
Eq.~\eqref{eq:lr-weight-invariance}.

\subsubsection{Level--rank correspondence for the WZW categories}
\label{subsec:level-rank-wzw}

\begin{figure}[t]
  \hypertarget{fig:transpose}{}
  \includegraphics[width=0.9\columnwidth]{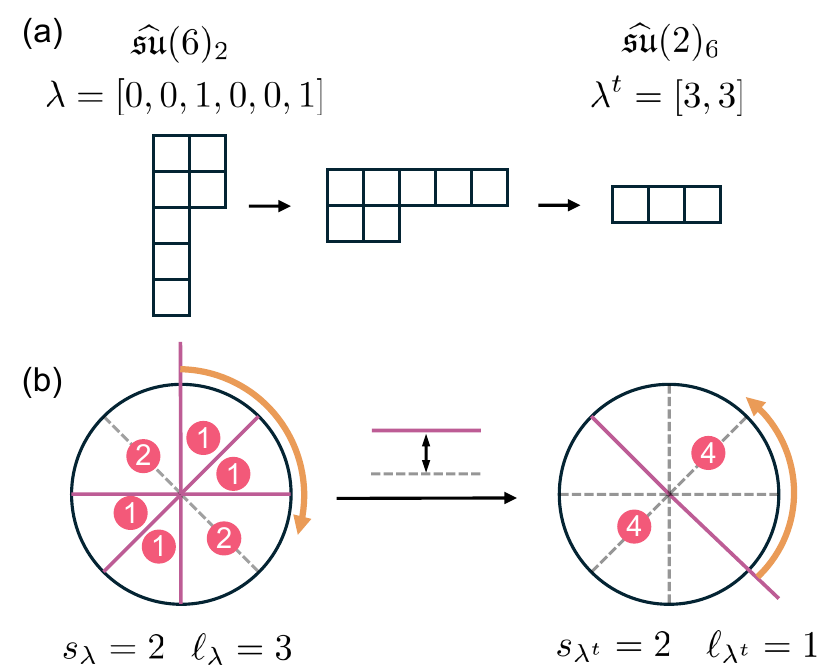}
  \caption{\label{fig:transpose}
  Level--rank correspondence between
  $\widehat{\mathfrak{su}}(6)_2$ and
  $\widehat{\mathfrak{su}}(2)_6$.
  (a) Young diagram associated with the finite-dimensional part of the affine weight $\lambda=[0,0,1,0,0,1]$.
  Transposing the diagram and removing the two complete columns of height $2$ 
  gives the diagram associated with $\lambda^t=[3,3]$.
  (b) Circular representations of the corresponding simple-current orbits.
  Each circle is divided into $n+k=8$ equal sectors with $n$ pink solid and $k$ gray dashed spokes.
  The number of sectors in each gap between consecutive solid spokes represents the 
  corresponding shifted affine Dynkin labels $\lambda_i+1$.
  Exchanging the solid and dashed spokes and reversing
  the reading direction yields the level--rank-dual orbit.
  Choosing a different solid spoke as the starting point implements a simple-current action.
  Both circular configurations have twofold rotational symmetry
  preserving the spoke types, and hence have the same stabilizer order, $s_\lambda=s_{\lambda^t}=2$, 
  whereas their orbit lengths are $\ell_\lambda=3$ and $\ell_{\lambda^t}=1$, 
  which is consistent with Eq.~\eqref{eq:lr-proof-orbit-lengths}.
}
\end{figure}

As introduced in Sec.~\ref{sec:simple-current-screening}, 
an integrable highest-weight representation of $\widehat{\mathfrak{su}}(n)_k$ is represented by 
its affine Dynkin label $\lambda=[\lambda_0, \lambda_1,...,\lambda_{n-1}]$, 
where the nonnegative integers $\lambda_i$ satisfy $\sum_{i=0}^{n-1}\lambda_i=k$, 
as all comarks of $\widehat{\mathfrak{su}}(n)$ are equal to $1$.
We choose the generator $J_0$ of the order-$n$ simple-current group to act by cyclically permuting
the affine Dynkin labels as in Eq.~\eqref{eq:affine-rotation}.

Let $[\lambda]$ denote the simple-current orbit of the integrable highest-weight representation $\lambda$, 
and $Y_\lambda$ be the Young diagram associated with its finite-dimensional part, 
chosen inside the $(n-1)\times k$ integrability rectangle.
As the Dynkin label $\lambda_i$ provides the number of columns of height $i$,
the congruence charge of $\lambda$ is given by the number of boxes in $Y_\lambda$ modulo $n$:
\begin{equation}
  c(\lambda)=\abs{Y_\lambda} \pmod n,
  \label{eq:lr-proof-box-number}
\end{equation}
where $\abs{Y_\lambda}$ denotes the total number of boxes in $Y_\lambda$.

The level--rank map is constructed by first transposing $Y_\lambda$
and then removing every complete column of height $k$.  
The resulting Young diagram defines an integrable highest-weight representation of $\widehat{\mathfrak{su}}(k)_n$, 
which we denote by $\lambda^t$. 
Figure~\ref{fig:transpose}(a) illustrates this construction for a simple example.
Because removing height-$k$ columns changes the box number by an integer multiple of $k$, we obtain
\begin{equation}
  \abs{Y_{\lambda^t}} = \abs{Y_{\lambda}} \pmod k.
  \label{eq:lr-proof-box-mod-k}
\end{equation} 
Furthermore, the known level--rank relation between the modular $S$ matrices
implies that Young-diagram transposition preserves the quantum 
dimension~\cite{naculichGrouplevelDualityWZW1990,mlawerGrouplevelDualityWZW1991},
\begin{equation}
  d_\lambda^{(n,k)}=d_{\lambda^t}^{(k,n)}.
  \label{eq:lr-proof-qdim}
\end{equation}
We note that the transposition operation is not generally bijective 
on the set of integrable highest-weight representations.
Instead, it induces a bijection between the simple-current orbits.
This level--rank correspondence can be seen directly from a circular representation, 
whose example is illustrated in Fig.~\ref{fig:transpose}(b)~\cite{altschulerBranchingRulesConformal1990}.

To construct the circular representation of $[\lambda]$, 
we first divide a circle into $n+k$ equal sectors and choose $n$
of the dividing spokes to be solid, leaving the remaining $k$ spokes dashed.
Starting from an arbitrary solid spoke, 
we arrange the solid spokes so that the successive
clockwise gaps between them contain
$\lambda_0+1,\ldots,\lambda_{n-1}+1$ sectors.
Conversely, the affine Dynkin labels are recovered by counting the
sectors in the successive gaps between solid spokes and subtracting one from each count.
Choosing a different solid spoke as the starting point cyclically permutes
the affine Dynkin labels and therefore implements the action of a power of the simple-current generator $J_0$.
Thus, with the reading direction fixed, 
a circular configuration considered up to rotation, without a distinguished starting spoke, 
represents precisely a single simple-current orbit.

In this representation, the level--rank map exchanges solid 
and dashed spokes and reverses the reading direction.
In the resulting configuration, there are $k$ solid spokes.
Let $g_0,\ldots,g_{k-1}$ denote the numbers of sectors in the successive gaps between these spokes. 
Because the $k$ gaps partition all $n+k$ sectors of the circle, $\sum_{j=0}^{k-1}g_j=n+k$.
The corresponding affine Dynkin labels $\mu_j=g_j-1\geq0$ therefore satisfy
\begin{equation}
  \sum_{j=0}^{k-1}\mu_j=(n+k)-k=n.
\end{equation}
Thus, they define an integrable weight of $\widehat{\mathfrak{su}}(k)_n$, 
and the resulting circular configuration represents the simple-current orbit $[\lambda^t]$.
Applying the same operation twice restores the original circular configuration.
Consequently, this construction defines a bijection
\begin{equation}
  \tau:[\lambda]\longmapsto[\lambda^t]
  \label{eq:lr-proof-orbit-map}
\end{equation}
between the simple-current orbits of
$\widehat{\mathfrak{su}}(n)_k$ and $\widehat{\mathfrak{su}}(k)_n$.
Together with Eq.~\eqref{eq:lr-proof-qdim}, 
this bijection shows that corresponding orbits have the same quantum dimension. 
Figures~\ref{fig:orbit}(a) and \ref{fig:orbit}(c) illustrate this correspondence: 
the orange and purple orbits are paired under level--rank duality 
and have quantum dimensions $1$ and $\varphi$, respectively.

Let $\ell_\lambda:=|[\lambda]|$ denote the length of the simple-current orbit $[\lambda]$.
Its stabilizer is defined as the subgroup of the simple-current elements
that leave $\lambda$ unchanged as
\begin{equation}
  \operatorname{Stab}(\lambda):=\{J_0^r\mid r\in\mathbb Z_n,\ J_0^r\lambda=\lambda\}.
  \label{eq:lr-proof-stabilizer}
\end{equation}
By the orbit--stabilizer theorem, the stabilizer order $s_\lambda:=|\operatorname{Stab}(\lambda)|$ is related to the orbit length by 
\begin{equation}
  s_\lambda=\frac{n}{\ell_\lambda}.
\end{equation}
By definition, each distinct member of $[\lambda]$ appears
$s_\lambda$ times in the list $\{J_0^r\lambda\}_{r=0}^{n-1}$.
The level--rank correspondence also preserves stabilizer orders~\cite{naculichSuperconformalCosetEquivalence1997},
\begin{equation}
  s_{\lambda^t}=s_\lambda.
  \label{eq:lr-proof-stabilizer-equality}
\end{equation}
This known property has a direct interpretation in the circular representation. 
Exchanging solid and dashed spokes and reversing the reading direction preserves the number
of rotations that leave the circular configuration unchanged.
Therefore, the corresponding orbit lengths satisfy
\begin{equation}
  \ell_\lambda=\frac{n}{s_\lambda}, \qquad \ell_{\lambda^t}=\frac{k}{s_\lambda}.
  \label{eq:lr-proof-orbit-lengths}
\end{equation}

\subsubsection{Generating function}
\label{subsec:lr-proof-generating-function}

To organize the level--rank comparison, 
we introduce a generating function $F_{n,k}^{(L)}(z)$ for $z\in\mathbb{C}$ 
with fixed boundary length $L$ as
\begin{equation}
  F_{n,k}^{(L)}(z) :=\sum_{\lambda_1,\ldots,\lambda_L\in\mathcal{I}_{n,k}}
  N_{\lambda_1\cdots\lambda_L}^{(n,k)\,0}
  \prod_{i=1}^{L}\left(d_{\lambda_i}^{(n,k)}\right)^z.
  \label{eq:lr-proof-generating-function}
\end{equation}
Here $\mathcal{I}_{n,k}$ denotes the set of 
integrable highest weights of $\widehat{\mathfrak{su}}(n)_k$.
This generating function combines the vacuum-fusion multiplicities with powers of the quantum dimensions.
The same weighted sum appears in the calculation of the R\'enyi entropies of 
the Levin--Wen model~\cite{flammiaTopologicalEntanglementRenyi2009}.

For any function $f$ on $\mathcal{I}_{n,k}$, the sum over all integrable highest weights 
can be decomposed into sums over simple-current orbits as
\begin{equation}
  \sum_{\lambda\in\mathcal{I}_{n,k}} f(\lambda) =\sum_{[\lambda]}\frac{1}{s_\lambda} \sum_{r=0}^{n-1}f(J_0^r\lambda).
  \label{eq:lr-proof-orbit-counting}
\end{equation}
Indeed, as $r$ runs over $\mathbb Z_n$, each of the $\ell_\lambda$ distinct
members of the orbit $[\lambda]$ appears exactly $s_\lambda=n/\ell_\lambda$ times.
The factor $1/s_\lambda$ therefore removes this overcounting. 

Applying Eq.~\eqref{eq:lr-proof-orbit-counting} independently to each label sum 
in Eq.~\eqref{eq:lr-proof-generating-function}, and using
$d_{J_0^r\lambda}=d_\lambda$, gives
\begin{align}
  F_{n,k}^{(L)}(z) &=\sum_{[\lambda_1],\ldots,[\lambda_L]} \left( \prod_{i=1}^{L} \frac{(d_{\lambda_i}^{(n,k)})^z}{s_{\lambda_i}} \right) \notag \\
  &\qquad \qquad \sum_{r_1,\ldots,r_L\in\mathbb Z_n} N_{J_0^{r_1}\lambda_1\cdots J_0^{r_L}\lambda_L}^{(n,k)\,0}.
  \label{eq:lr-proof-orbit-decomposition}
\end{align}
By the covariance of the fusion coefficients under the simple-current action, we have 
$N_{(J_0\mu) \nu}^\lambda = N_{\mu \nu}^{J_0^{-1}\lambda}$~\cite{schellekensSimpleCurrentsModular1990}. 
Therefore, the vacuum fusion multiplicity in Eq.~\eqref{eq:lr-proof-orbit-decomposition} can be recast as
\begin{equation}
  N_{J_0^{r_1}\lambda_1\cdots J_0^{r_L}\lambda_L}^{(n,k)\,0} =N_{\lambda_1\cdots\lambda_L}^{(n,k)\,J_0^{-R}0},
  \label{eq:lr-proof-move-simple-current}
\end{equation}
where $R=\sum_{i=1}^{L}r_i\pmod n.$
For every fixed $R\in\mathbb Z_n$, there are exactly $n^{L-1}$ tuples
$(r_1,\ldots,r_L)$ whose sum equals $R$ modulo $n$. 
Indeed, the first $L-1$ entries can be chosen arbitrarily, 
after which the last entry is uniquely determined. Hence, the sum in Eq.~\eqref{eq:lr-proof-orbit-decomposition} can be rewritten as
\begin{equation}
  \sum_{r_1,\ldots,r_L\in\mathbb Z_n} N_{J_0^{r_1}\lambda_1\cdots J_0^{r_L}\lambda_L}^{(n,k)\,0}=n^{L-1}\sum_{R=0}^{n-1}
  N_{\lambda_1\cdots\lambda_L}^{(n,k)\,J_0^R0},
  \label{eq:lr-proof-input-orbit-sum}
\end{equation}
where we have relabeled $R\mapsto-R$ in the final sum.
For convenience, we define the simple-current output sum by
\begin{equation}
  \mathcal N_{n,k}([\lambda_1],\ldots,[\lambda_L]) :=\sum_{R=0}^{n-1}
  N_{\lambda_1\cdots\lambda_L}^{(n,k)\,J_0^R0}.
  \label{eq:lr-proof-orbit-fusion-sum}
\end{equation}
Replacing any representative $\lambda_i$ by $J_0^p\lambda_i$ for some $p\in\mathbb Z_n$ merely
permutes the terms in the sum over $R$, so $\mathcal{N}_{n,k}$ depends only on 
the simple-current orbits $[\lambda_1],\ldots,[\lambda_L]$, not on the chosen representatives.

Combining Eqs.~\eqref{eq:lr-proof-orbit-decomposition} and
\eqref{eq:lr-proof-input-orbit-sum}, we obtain the exact identity
\begin{align}
  F_{n,k}^{(L)}(z)=n^{L-1} \sum_{[\lambda_1],\ldots,[\lambda_L]}
  &\mathcal N_{n,k}([\lambda_1],\ldots,[\lambda_L]) \notag \\
  &\qquad \times\left( \prod_{i=1}^{L} \frac{(d_{\lambda_i}^{(n,k)})^z}{s_{\lambda_i}} \right).
  \label{eq:lr-proof-generating-orbit-form}
\end{align}
The level--rank map provides a bijection between simple-current orbits 
and preserves their quantum dimensions and stabilizer orders.
Equation~\eqref{eq:lr-proof-generating-orbit-form} therefore reduces 
the proof of the level--rank relation for the generating functions 
to establishing the level--rank relation of the simple-current output sum. 
Indeed, as we will show in the next subsection, 
it turns out to be invariant under the level--rank map.

\subsubsection{Level--rank invariance of the simple-current output sum}
\label{subsec:lr-proof-output-sum}

In this subsection, we prove that the simple-current output sum is preserved under the level--rank map:
\begin{equation}
  \mathcal N_{n,k}([\lambda_1],\ldots,[\lambda_L])=\mathcal N_{k,n}([\lambda^t_1],\ldots,[\lambda^t_L]).
  \label{eq:lr-proof-orbit-fusion-duality}
\end{equation}
Let $g=\gcd(n,k)$ and define the total number of boxes in the Young diagrams 
associated with the boundary configuration as
\begin{equation}
  C:=\sum_{i=1}^{L}\abs{Y_{\lambda_i}}.
  \label{eq:lr-proof-C-and-g}
\end{equation}
Charge conservation and $c(J_0^R0)=Rk\pmod n$ imply that
$N_{\lambda_1\cdots\lambda_L}^{(n,k)\,J_0^R0}$ can be nonzero only if
\begin{equation}
  C-Rk=0\pmod n.
  \label{eq:lr-proof-R-congruence}
\end{equation}
Let us define the set of all $R\in\mathbb Z_n$ that satisfy this congruence as
\begin{equation}
  \mathcal R_C:=\{R\in\mathbb Z_n\mid C-Rk=0\pmod n\}.
  \label{eq:lr-proof-R-set}
\end{equation}
Then, $\mathcal R_C$ is empty when $g$ does not divide $C$, 
and contains exactly $g$ elements when $g$ divides $C$.  
If $R_0$ is one solution, these elements are given by
\begin{equation}
  R_t=R_0+t\frac{n}{g}\pmod n,
  \label{eq:lr-proof-R-parametrization}
\end{equation}
where $t=0,1,\ldots,g-1$.
Similarly, we define the corresponding total number of boxes after the level--rank map as
\begin{equation}
  \bar{C}:=\sum_{i=1}^L \abs{Y_{\lambda^t_i}}.
  \label{eq:lr-proof-dual-C}
\end{equation}
Since $c(\bar{J}_0^S0)=Sn\pmod k$, charge conservation allows $S$ 
only if $\bar{C}-Sn=0\pmod k$.
As Eq.~\eqref{eq:lr-proof-box-mod-k} gives $\bar{C}=C\pmod k$,
the set of all $S$ that satisfy charge conservation is
\begin{equation}
  \mathcal S_C:=\{S\in\mathbb Z_k\mid C-Sn=0\pmod k\}.
  \label{eq:lr-proof-S-set}
\end{equation}
The set $\mathcal S_C$ is likewise empty when $g$ does not divide $C$, 
and contains exactly $g$ elements when $g$ divides $C$.
For $R\in\mathcal R_C$, define
\begin{equation}
  f(R):=\frac{C-Rk}{n}\pmod k.
  \label{eq:lr-proof-f-map}
\end{equation}
This expression is an integer because $R$ satisfies
Eq.~\eqref{eq:lr-proof-R-congruence}.  
Setting $S=f(R)$, we obtain $Sn=C-Rk\pmod k$, and thus
\begin{equation}
  C-Sn=Rk=0\pmod k.
\end{equation}
Therefore, $f(R)\in\mathcal S_C$, so $f:\mathcal R_C\to\mathcal S_C$ is well-defined.  
The map $f$ is injective: if $f(R_1)=f(R_2)\pmod k$, then for some $q\in\mathbb Z$,
\begin{equation}
  \frac{C-R_1k}{n}-\frac{C-R_2k}{n}=qk,
\end{equation}
which implies $R_1-R_2=-qn$ and hence $R_1=R_2\pmod n$.  
Since the domain $\mathcal{R}_C$ and codomain $\mathcal{S}_C$ have the same finite cardinality $g$, 
$f$ is bijective.  
More explicitly, Eq.~\eqref{eq:lr-proof-R-parametrization} gives
\begin{equation}
  f(R_t)=f(R_0)-t\frac{k}{g}\pmod k,
  \label{eq:lr-proof-f-parametrization}
\end{equation}
and $k/g$ has order $g$ in $\mathbb Z_k$.

It remains to show that 
this bijection is precisely the one selected by the
level--rank relation for the fusion coefficients.  
In the conventions used here, this relation 
reads~\cite{mlawerGrouplevelDualityWZW1991,naculichGrouplevelDualityWZW1990}
\begin{equation}
  N_{\lambda_1\cdots\lambda_L}^{(n,k)\,\rho}=N_{\lambda^t_1\cdots\lambda^t_L}^{(k,n)\,\bar{J}_0^{\Delta(\rho)}\rho^t},
  \label{eq:lr-proof-standard-fusion-duality}
\end{equation}
where
\begin{equation}
  \Delta(\rho)=\frac{C-\abs{Y_{\rho}}}{n}\pmod k.
\end{equation}
For two input representations, Eq.~\eqref{eq:lr-proof-standard-fusion-duality} is 
the standard level--rank relation for fusion coefficients; 
the $L$-input form follows by repeated fusion and simple-current covariance.
A different orientation convention for 
the simple-current generators may change the signs of their exponents in
Eq.~\eqref{eq:lr-proof-standard-fusion-duality}, but only permutes the orbit
sums below.

We now choose $\rho=J_0^R0$.  A representative Young diagram for this simple
current is a rectangle with $R$ rows and $k$ columns, 
and hence $|Y_\rho|=Rk$ and $c(J_0^R0) = Rk \pmod n$.
After transposition the diagram is a rectangle with $k$ rows and $R$ columns.  
All $R$ columns have the full height $k$ and are therefore removed 
in the definition of the level--rank map. Consequently,
\begin{equation}
  (J_0^R0)^t=0.
  \label{eq:lr-proof-transpose-simple-current}
\end{equation}
Substituting this into Eq.~\eqref{eq:lr-proof-standard-fusion-duality} gives, for
every $R\in\mathcal R_C$,
\begin{equation}
  N_{\lambda_1\cdots\lambda_L}^{(n,k)\,J_0^R0}=N_{\lambda^t_1\cdots\lambda^t_L}^{(k,n)\,\bar{J}_0^{(C-Rk)/n}0}
  =N_{\lambda^t_1\cdots\lambda^t_L}^{(k,n)\,\bar{J}_0^{f(R)}0}.
  \label{eq:lr-proof-termwise-fusion-duality}
\end{equation}
Terms with $R\notin\mathcal R_C$ vanish by the charge selection rule.
Because $f$ is a bijection from $\mathcal R_C$ to $\mathcal S_C$, summing
Eq.~\eqref{eq:lr-proof-termwise-fusion-duality} gives
\begin{align}
  \sum_{R=0}^{n-1}N_{\lambda_1\cdots\lambda_L}^{(n,k)\,J_0^R0}
  &=\sum_{R\in\mathcal R_C}N_{\lambda^t_1\cdots\lambda^t_L}^{(k,n)\,\bar{J}_0^{f(R)}0}\nonumber\\
  &=\sum_{S\in\mathcal S_C}N_{\lambda^t_1\cdots\lambda^t_L}^{(k,n)\,\bar{J}_0^S0}\nonumber\\
  &=\sum_{S=0}^{k-1}N_{\lambda^t_1\cdots\lambda^t_L}^{(k,n)\,\bar{J}_0^S0},
  \label{eq:lr-proof-summed-fusion-duality}
\end{align}
which proves Eq.~\eqref{eq:lr-proof-orbit-fusion-duality}.  
This argument also covers the case in which $g$ does not divide $C$, 
because then both sides vanish. 

\subsubsection{Generating-function identity}
\label{subsec:lr-proof-generating-identity}

Applying Eq.~\eqref{eq:lr-proof-generating-orbit-form} to the dual $\widehat{\mathfrak{su}}(k)_n$ theory gives
\begin{align}
  F_{k,n}^{(L)}(z)=k^{L-1} \sum_{[\mu_1],\ldots,[\mu_L]}
  &\mathcal N_{k,n}([\mu_1],\ldots,[\mu_L]) \notag \\
  &\qquad \times\left( \prod_{i=1}^{L} \frac{(d_{\mu_i}^{(k,n)})^z}{s_{\mu_i}} \right).
  \label{eq:lr-proof-dual-generating-orbit-form}
\end{align}
Using the orbit bijection $[\mu_i]=[\lambda^t_i]$, 
the quantum dimensions, stabilizer orders, and simple-current output sums agree 
by Eqs.~\eqref{eq:lr-proof-qdim}, \eqref{eq:lr-proof-stabilizer-equality}, 
and \eqref{eq:lr-proof-orbit-fusion-duality}, respectively. 
The orbit sums in Eqs.~\eqref{eq:lr-proof-generating-orbit-form} 
and \eqref{eq:lr-proof-dual-generating-orbit-form} therefore coincide term by term.
The only remaining difference is the overall prefactor, 
yielding the generating-function identity
\begin{equation}
  F_{k,n}^{(L)}(z)=\left(\frac{k}{n}\right)^{L-1}F_{n,k}^{(L)}(z).
  \label{eq:lr-proof-generating-identity}
\end{equation}

As a special case, consider $L=2$ and $z=1$.  
The vacuum-fusion multiplicity reduces to the Kronecker delta as $N_{\lambda\mu}^{0}=\delta_{\mu,\lambda^*}$, 
where $\lambda^*$ denotes the conjugate representation. 
Because $d_{\lambda^*}=d_\lambda$, 
the generating function 
becomes the squared total quantum dimension of the category:
\begin{equation}
  F_{n,k}^{(2)}(1)=\sum_\lambda d_\lambda^2=\mathcal D_{n,k}^2.
\end{equation}
Equation~\eqref{eq:lr-proof-generating-identity} therefore reproduces 
the known level--rank relation~\cite{mlawerGrouplevelDualityWZW1991}:
\begin{equation}
  \mathcal D_{k,n}^2=\frac{k}{n}\mathcal D_{n,k}^2.
  \label{eq:lr-proof-total-dimension}
\end{equation}

\subsubsection{Weighted modular-energy distribution}
\label{subsec:lr-proof-weighted-modular-energy}

From the generating function, we derive the level--rank relation of the 
weighted modular-energy distribution in Eq.~\eqref{eq:lr-weight-invariance}.
Define the boundary-configuration independent part of the modular energy by
\begin{equation}
  E_{0\,(n,k)}^{(L)}:=(L-1)\log\mathcal D_{n,k}^2.
  \label{eq:lr-proof-fixed-point-energy}
\end{equation}
As $E = E_{0\,(n,k)}^{(L)} - \sum_{i=1}^{L}\log d_{\lambda_i}^{(n,k)}$,
the generating function can be expressed as
\begin{equation}
  F_{n,k}^{(L)}(z)=\sum_{E}g_{n,k}^{(L)}(E)e^{z(E_{0\,(n,k)}^{(L)}-E)}.
  \label{eq:lr-proof-generating-from-energy}
\end{equation}
The level--rank relation for the squared total quantum dimension in Eq.~\eqref{eq:lr-proof-total-dimension}
gives 
\begin{equation}
  E_{0\,(k,n)}^{(L)}=E_{0\,(n,k)}^{(L)}+\Delta_L^{(n,k)},
\end{equation}
where
\begin{equation}
  \Delta_L^{(n,k)}:=(L-1)\log\frac{k}{n}.
  \label{eq:lr-proof-energy-gap}
\end{equation}
After shifting the energy variable by $\Delta_L^{(n,k)}$, 
the generating function of the dual theory
can be expressed as
\begin{equation}
  F_{k,n}^{(L)}(z)=\sum_{E} g_{k,n}^{(L)}(E+\Delta_L^{(n,k)})e^{z(E_{0\,(n,k)}^{(L)}-E)}.
  \label{eq:lr-proof-dual-generating-from-energy}
\end{equation}
Since the functions $e^{zx}$ with distinct real values of $x$ are
linearly independent, 
comparing Eqs.~\eqref{eq:lr-proof-generating-identity}, \eqref{eq:lr-proof-generating-from-energy}, 
and \eqref{eq:lr-proof-dual-generating-from-energy} yields
\begin{equation}
  g_{k,n}^{(L)}(E+\Delta_L^{(n,k)})=\left(\frac{k}{n}\right)^{L-1}g_{n,k}^{(L)}(E).
  \label{eq:lr-proof-degeneracy-duality}
\end{equation}
Thus, under the level--rank map, the modular-energy levels are shifted uniformly by $\Delta_L^{(n,k)}$, 
while their degeneracies are multiplied by the energy-independent factor $(k/n)^{L-1}$. 

Finally, the relation of the weighted modular-energy distribution is obtained as
\begin{align}
  W_{k,n}^{(L)}(E+\Delta_L^{(n,k)})&=g_{k,n}^{(L)}(E+\Delta_L^{(n,k)})e^{-E-\Delta_L^{(n,k)}}\notag\\
  &=\left(\frac{k}{n}\right)^{L-1}g_{n,k}^{(L)}(E)e^{-E-\Delta_L^{(n,k)}}\notag\\
  &=g_{n,k}^{(L)}(E)e^{-E}=W_{n,k}^{(L)}(E).
  \label{eq:lr-proof-weight-duality}
\end{align}
In the third line, we used $e^{-\Delta_L^{(n,k)}} = \left(\frac{n}{k}\right)^{L-1}$.
The multiplicative change in the degeneracy is therefore exactly
canceled by the change in the factor $e^{-E}$.
Taking the distributions to vanish outside their respective supports, 
Eq.~\eqref{eq:lr-proof-weight-duality} yields the level--rank relation of the weighted modular-energy distribution in Eq.~\eqref{eq:lr-weight-invariance}.

\section{Applications of the general framework}
\label{sec:case-study}

In this section, we apply the general framework to four input categories,
illustrating periodic modular dynamics, charge-induced frequency extinction,
level--rank duality, and the reduction of the candidate frequency set by
multiplicative relations among quantum dimensions.

\subsection{Fibonacci category}
\label{sec:fibonacci}

\begin{figure}[t]
  \hypertarget{fig:Fib}{}
  \includegraphics[width=\columnwidth]{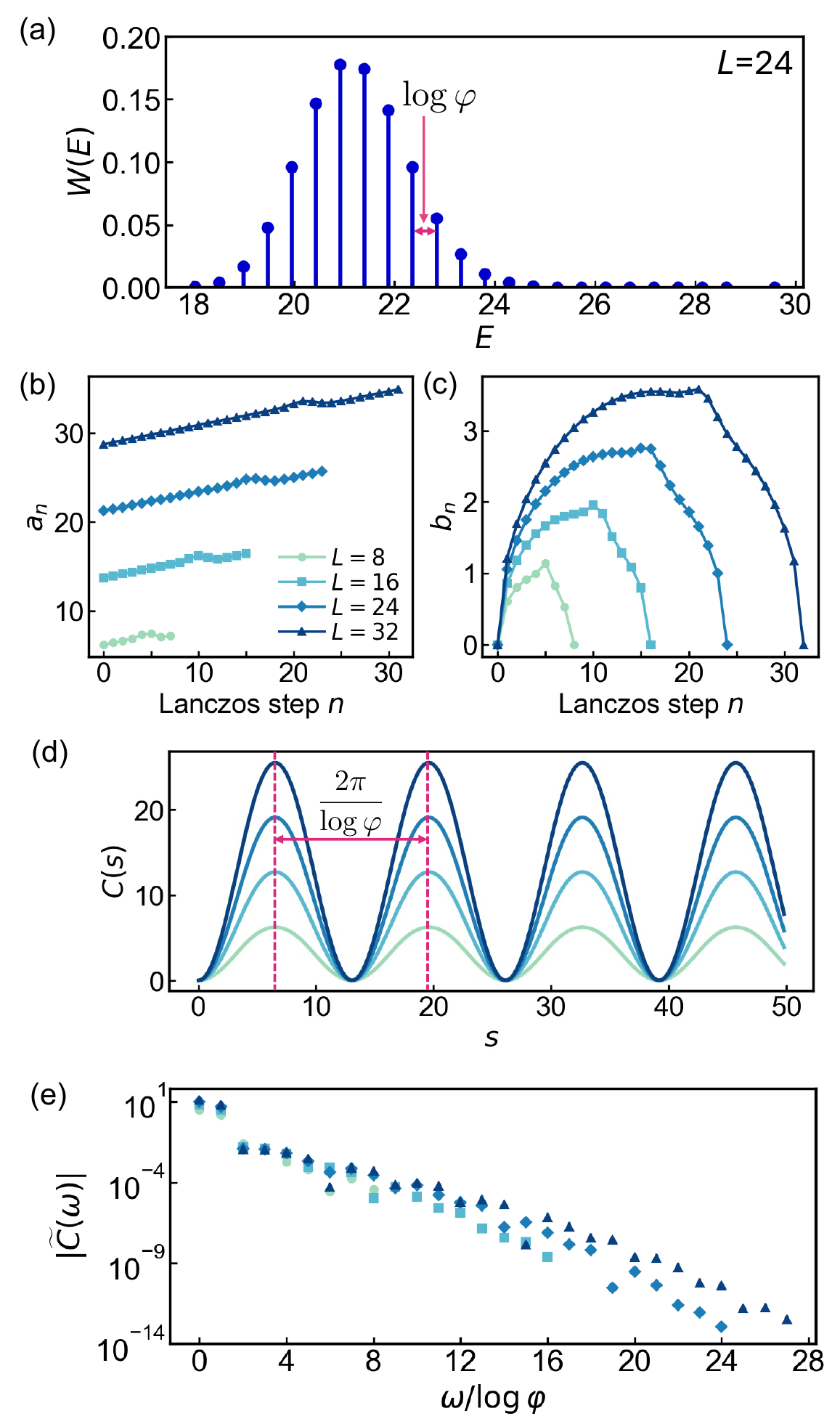}
  \caption{\label{fig:Fib}
  Modular spread complexity for the Fibonacci category.
  (a) Weighted modular-energy distribution $W(E)$ for $L=24$.
  The modular energies form an equally spaced spectrum with level spacing $\log\varphi$, where $\varphi=\frac{1+\sqrt{5}}{2}$ is the golden ratio.
  The level corresponding to $n_\tau=1$ is absent because a single $\tau$ cannot fuse to the vacuum.
  (b), (c) Diagonal and off-diagonal Lanczos coefficients $\{a_n\}$ and $\{b_n\}$, respectively, for $L=8, 16, 24$, and $32$.
  (d) Modular spread complexity $C(s)$, exhibiting periodic behavior with period $2\pi/\log\varphi$.
  (e) Fourier amplitudes of the modular spread complexity, $|\widetilde{C}(\omega)|$, plotted against $\omega/\log\varphi$.
  Colors and symbols in panels (b)--(e) denote the same values of $L$.
  }
\end{figure}

As the first example, we consider the Fibonacci category,
one of the simplest non-pointed fusion categories.
It can be realized as the category of
integrable highest-weight representations of the affine Lie algebra $\widehat{\mathfrak{g}}_2$ at level $1$.
The category has two edge labels $\mathcal{I}=\{1,\tau\}$
with quantum dimensions $1$ and $\varphi$, respectively, where $\varphi=\frac{1+\sqrt{5}}{2}$ is the golden ratio.
Thus $N_d=1$, with $(d_0,d_1)=(1,\varphi)$.
The only nontrivial fusion rule is $\tau\otimes\tau=1 \oplus \tau$, i.e., $N_{\tau\tau}^1=N_{\tau\tau}^\tau=1$.
For a boundary of length $L\geq2$, the occupation number vector 
is specified by the number $n_\tau$ of boundary links labeled by $\tau$ as
\begin{equation}
  \bm{n}=(n_0,n_1)=(L-n_\tau,n_\tau).
\end{equation}
The corresponding modular energy is given by
\begin{equation}
  E(\bm{n})=(L-1)\log (1+\varphi^2) - n_\tau\log\varphi,
\end{equation}
and the corresponding occupation degeneracy is
\begin{equation}
  \widetilde g(\bm n)=
  \begin{cases}
    1, & n_\tau=0,\\
    \displaystyle\binom{L}{n_\tau}F_{n_\tau-1},
      & 1\leq n_\tau\leq L,
  \end{cases}
\end{equation}
where $F_0=0$, $F_1=1$, and $F_{m+1}=F_m+F_{m-1}$ for $m\geq1$.
Here, $F_{n_\tau-1}$ counts the fusion channels 
through which $n_\tau$ copies of $\tau$ can fuse to the vacuum,
while the binomial coefficient counts
the possible placements of the $\tau$ labels along the boundary.

Figure~\ref{fig:Fib}(a) shows the weighted modular-energy distribution $W(E)$ for $L=24$.
The modular energies form an equally spaced spectrum with level spacing $\log\varphi$, 
but the level corresponding to $n_\tau=1$ is absent
because a single $\tau$ cannot fuse to the vacuum.
All other occupation number vectors have nonzero degeneracy.
This exclusion arises from the fusion rule rather than a congruence
charge, since the congruence group of $G_2$ is trivial.
Figures~\ref{fig:Fib}(b) and \ref{fig:Fib}(c) present
the diagonal and off-diagonal Lanczos coefficients, respectively.
As the dimension of the Krylov space is equal to 
the number of distinct modular energies with nonzero weight (see Appendix~\ref{app:kernel-cancellation}),
and there are exactly $L$ distinct energies with nonzero weight, 
the Krylov space has dimension $L$ and the corresponding Krylov chain terminates at $b_L=0$.

Figure~\ref{fig:Fib}(d) shows the modular spread complexity $C(s)$, 
exhibiting periodic behavior with period $T=2\pi/\log\varphi\simeq13.06$ for all $L\geq2$.
This periodicity follows from the equal spacing $\log\varphi$ of the modular energies. 
Accordingly, the frequency support consists of integer multiples of $\log\varphi$.
Figure~\ref{fig:Fib}(e) shows the Fourier amplitude $|\widetilde{C}(\omega)|$, 
with peaks at $\omega=m\log\varphi, \, m\in\mathbb Z$. 
The fundamental frequency $\omega=\log\varphi$ gives the dominant contribution to
the dynamics, while higher harmonics with $m>1$ are also present.
These higher-frequency contributions are not 
eliminated by cancellations involving the Lanczos kernel.

\subsection{$\widehat{\mathfrak{su}}(2)_4$}
\label{sec:su2-level4}

\begin{figure}[t]
  \hypertarget{fig:su2-4-1}{}
  \includegraphics[width=\columnwidth]{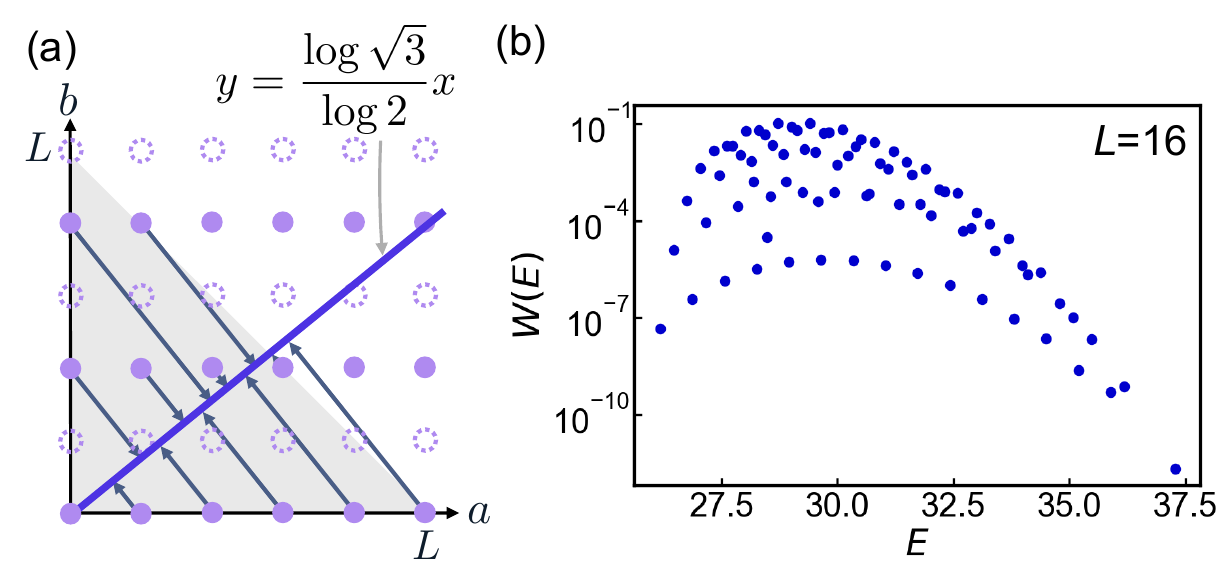}
  \caption{\label{fig:su2-4-1}
  Weighted modular-energy distribution $W(E)$ for the $\widehat{\mathfrak{su}}(2)_4$ input category.
  (a) Schematic illustration of the projection of the occupation lattice onto the modular-energy axis.
  The integers $a$ and $b$ count the boundary labels belonging to the quantum-dimension classes $d=2$ and $d=\sqrt{3}$, respectively.
  The shaded triangular region represents the finite-$L$ constraints $a\geq 0$, $b\geq 0$, and $a+b\leq L$.
  Occupation number vectors with odd $b$, indicated by dotted circles, violate the $\mathbb{Z}_2$ charge-conservation condition 
  and therefore have zero weight.
  (b) Weighted modular-energy distribution $W(E)$ for $L=16$.
  }
\end{figure}

\begin{figure}[thp]
  \hypertarget{fig:su2-4-2}{}
  \includegraphics[width=\columnwidth]{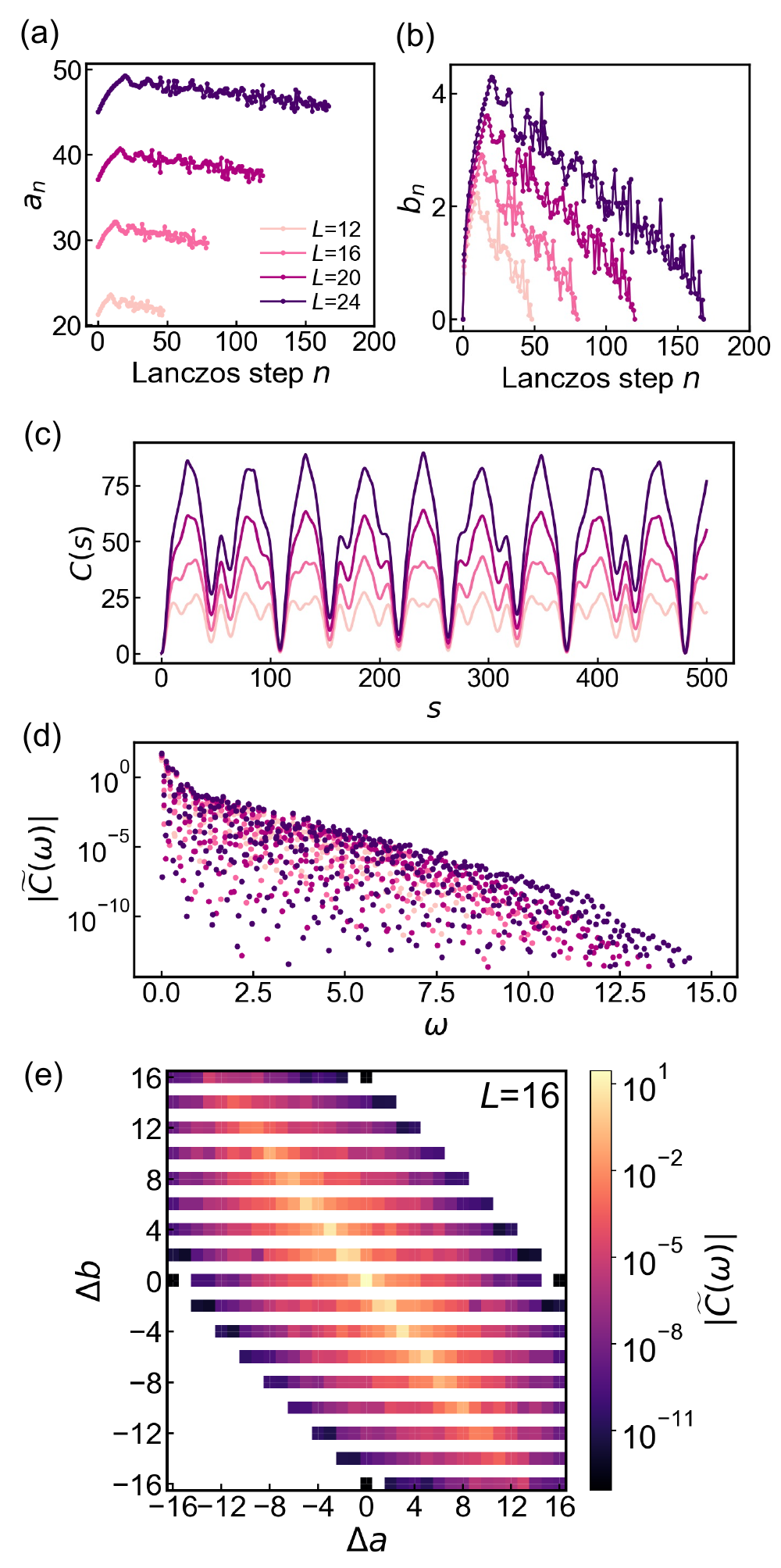}
  \caption{\label{fig:su2-4-2}
  Modular spread complexity for the $\widehat{\mathfrak{su}}(2)_4$ input category.
  (a), (b) Diagonal and off-diagonal Lanczos coefficients, $\{a_n\}$ and $\{b_n\}$, respectively, for $L=12, 16, 20$, and $24$.
  (c), (d) Modular spread complexity $C(s)$ and its Fourier amplitudes $|\widetilde{C}(\omega)|$, respectively.
  (e) Fourier amplitudes for $L=16$, resolved on the 
  displacement lattice $(\Delta a, \Delta b) \in \mathbb{Z}^2$, 
  where the corresponding frequency is $\omega(\Delta a,\Delta b)=\Delta a\log 2+\Delta b\log\sqrt{3}$. 
  The amplitudes vanish for odd $\Delta b$, as required by the $\mathbb Z_2$ extinction rule.
  The finite extent of the frequency support results from the finite boundary length $L$.
  Colors and symbols in panels (a)--(d) denote the same values of $L$.
  }
\end{figure}

Our second example is the $\widehat{\mathfrak{su}}(2)_4$ WZW input category.
Its five edge labels $\mathcal{I}=\{0,1/2,1,3/2,2\}$ have quantum
dimensions $1,\sqrt{3},2,\sqrt{3}$, and $1$, respectively.
Thus, there are two distinct quantum dimensions other than unity, $N_d=2$, 
and we set $(d_0, d_1, d_2) = (1, 2, \sqrt{3})$.
The occupation number vector is labeled by two integers $a$ and $b$ as $\bm{n}=(L-a-b,a,b)$,
where $a$ and $b$ count the boundary labels belonging to the quantum-dimension classes
$d_1=2$ and $d_2=\sqrt{3}$, respectively.
For a fixed $L$, the occupation lattice is two-dimensional,
and $\mathcal{N}_L$ consists of the integer points in the triangular
region $a,b\geq0$ and $a+b\leq L$ on the $(a,b)$ plane,
as shown by the gray region in Fig.~\ref{fig:su2-4-1}(a).
Since the squared total quantum dimension is $\mathcal{D}^2=12$,
the modular energy is given by
\begin{equation}
  E(a,b)=(L-1)\log 12 - a\log 2 - b\log \sqrt{3}.
\end{equation}
The configuration-dependent modular energies are obtained by projecting the lattice points
$(a,b)$ along the direction $(\log2,\log\sqrt3)$,
as shown by the blue line in Fig.~\ref{fig:su2-4-1}(a).
A displacement $(\Delta a,\Delta b)$ between two occupation number vectors generates the candidate frequency
$\omega(\Delta a,\Delta b)=\Delta a\log2+\Delta b\log\sqrt3$.
For a fixed $L$, the allowed displacements belong to the difference set of the occupation triangles. 
The corresponding candidate frequency set is given by
\begin{equation}
  \begin{split}
    \widetilde\Omega_L=\bigl\{&\omega(\Delta a,\Delta b)
      \mid (\Delta a,\Delta b)\in\mathbb Z^2,\\
      &|\Delta a|+|\Delta b|+|\Delta a+\Delta b|\leq2L\bigr\}.
  \end{split}
\end{equation}

However, not every occupation number vector admits fusion to the vacuum.
The congruence group of $\mathfrak{su}(2)$ is $\mathbb{Z}_2$,
and simple-current screening leaves the residual charge group
$\widetilde{G}_{\rm{sc}}=\mathbb{Z}_{\gcd(2,4)}=\mathbb{Z}_{2}$.
The simple-current orbits and their congruence charges are illustrated in Fig.~\ref{fig:orbit}(b).
Since distinct simple-current orbits have distinct quantum dimensions, 
no additional screening occurs between different orbits, and hence $H_{\mathrm{eq}}=\{0\}$. 
Moreover, $2$ and $\sqrt3$ are multiplicatively independent, 
meaning that no nontrivial integer powers of these dimensions have product one. 
The relation lattice is therefore trivial, $\mathcal{R}_d=\{0\}$ and
$H_{\rm rel}=\{0\}$, and the residual charge groups remain $G_{\rm sc}=G_E=\mathbb{Z}_{2}$.
The charges associated with the three quantum-dimension classes are $(q_0,q_1,q_2)=(0,0,1)$,
so the total residual charge of $\bm{n}=(L-a-b,a,b)$ is $b\pmod2$.
Occupation number vectors with odd $b$ 
violate the charge-conservation condition and hence
cannot fuse to the vacuum; consequently they have zero weight, 
as illustrated by the dotted circles in Fig.~\ref{fig:su2-4-1}(a).
The resulting weighted modular-energy distribution $W(E)$ is shown in Fig.~\ref{fig:su2-4-1}(b) for $L=16$.

Figures~\ref{fig:su2-4-2}(a) and \ref{fig:su2-4-2}(b) show the
diagonal and off-diagonal Lanczos coefficients, respectively.
Both initially increase and subsequently fluctuate within an overall declining envelope, 
with the off-diagonal coefficients approaching zero at the end of the chain.
The modular spread complexity in Fig.~\ref{fig:su2-4-2}(c) exhibits oscillations
with multiple frequencies, with no evident common period over the time interval shown.
Figure~\ref{fig:su2-4-2}(d) plots the corresponding Fourier amplitudes as a function of $\omega$, 
indicating that the largest amplitudes are concentrated at low frequencies.

Figure~\ref{fig:su2-4-2}(e) resolves the same amplitudes on the
displacement lattice $(\Delta a,\Delta b)$ for $L=16$.
A frequency with a nonzero amplitude must be generated by two nonzero-weight occupation number vectors. 
Because both vectors must have even $b$, 
their difference $\Delta b$ must also be even.
Furthermore, the multiplicative independence of $2$ and $\sqrt{3}$ ensures that 
each frequency uniquely determines its displacement: a frequency 
generated by an odd $\Delta b$ cannot also be generated by another displacement with even $\Delta b$.
Hence
\begin{equation}
  \widetilde C\!\left(\omega(\Delta a,\Delta b)\right)=0 \qquad\text{for odd }\Delta b.
  \label{eq:su2-4-2-charge-rule}
\end{equation}
This $\mathbb{Z}_2$ extinction rule in the frequency support
explains the alternating white rows in Fig.~\ref{fig:su2-4-2}(e). 
Even $\Delta b$ is a necessary condition for a nonzero Fourier amplitude;
the finite boundary length, vacuum-fusion rules, 
and cancellations involving the Lanczos kernel may impose further restrictions.

\subsection{$\widehat{\mathfrak{su}}(4)_2$}
\label{sec:su4-level2}

\begin{figure}[t]
  \hypertarget{fig:dual-24}{}
  \includegraphics[width=\columnwidth]{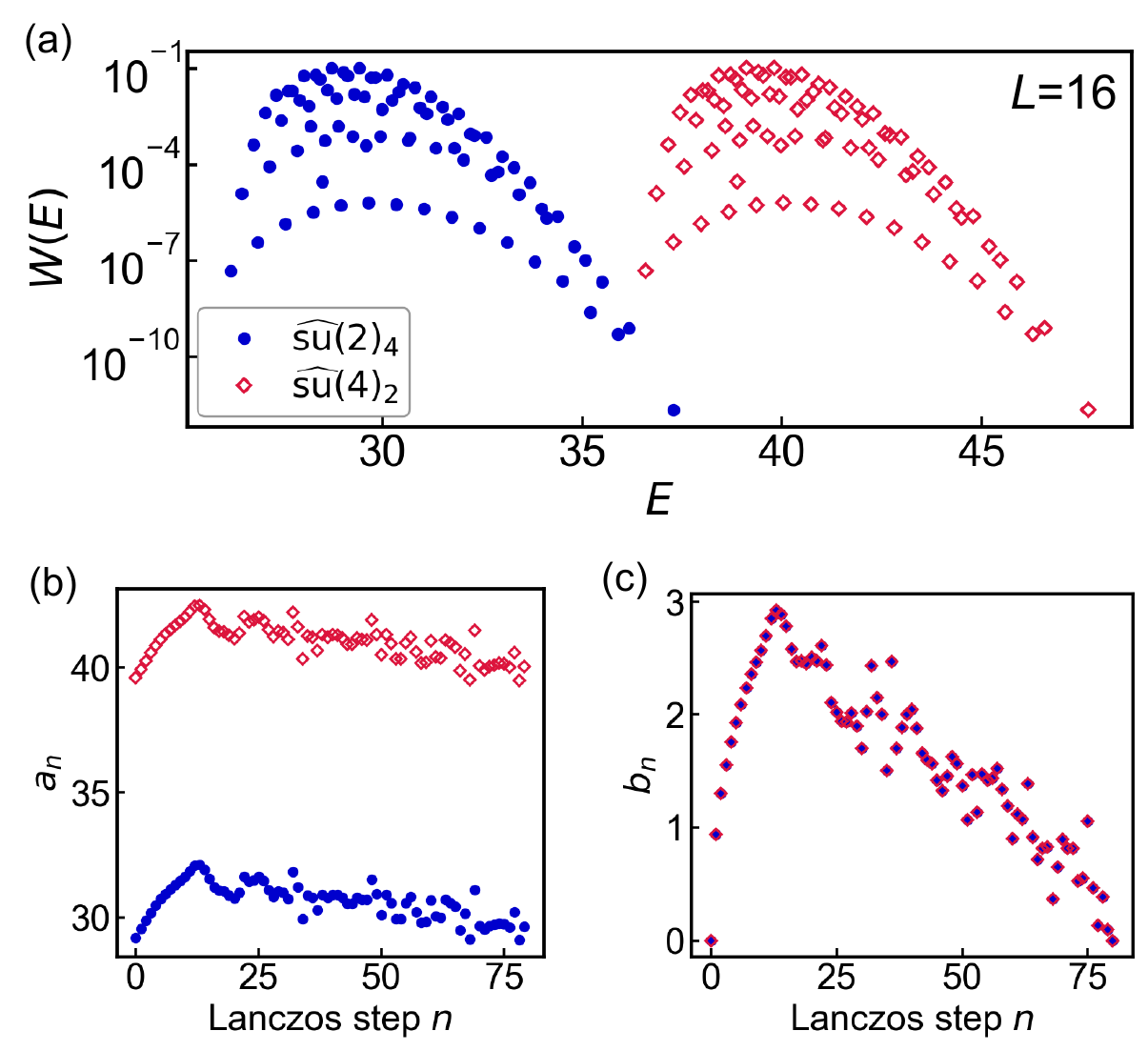}
  \caption{\label{fig:dual-24}
  Demonstration of the level--rank duality between the $\widehat{\mathfrak{su}}(2)_4$ 
  and $\widehat{\mathfrak{su}}(4)_2$ WZW input categories.
  (a) Weighted modular-energy distribution $W(E)$ for $L=16$.
  The two distributions are identical up to a constant shift 
  \mbox{$\Delta_{16}^{(2,4)}=15\log 2\sim 10.40$} in the modular energy, 
  as proved in Eq.~\eqref{eq:lr-proof-weight-duality}.
  (b), (c) Lanczos coefficients $\{a_n\}$ and $\{b_n\}$, respectively, for $L=16$.
  The diagonal coefficients $\{a_n\}$ differ by the same constant shift,
  while the off-diagonal coefficients $\{b_n\}$ are identical.
  }
\end{figure}

Next, we consider the $\widehat{\mathfrak{su}}(4)_2$ WZW input category.
This is the level--rank partner of $\widehat{\mathfrak{su}}(2)_4$.
Equation~\eqref{eq:lr-proof-weight-duality} predicts that
their weighted modular-energy distributions agree up to the energy shift \mbox{$\Delta_L^{(2,4)}=(L-1)\log2$}.
Figure~\ref{fig:dual-24}(a) illustrates this correspondence for $L=16$,
where \mbox{$\Delta_{16}^{(2,4)}=15\log2\sim10.40$}.
As shown in Fig.~\ref{fig:dual-24}(b), the diagonal Lanczos coefficients 
for the two categories differ by the same constant, 
while their off-diagonal coefficients coincide, as shown in Fig.~\ref{fig:dual-24}(c).
The uniform shift of all diagonal Lanczos coefficients 
adds a constant multiple of the identity to the effective Krylov Hamiltonian. 
It therefore modifies the time-evolved state only by an overall phase, 
leaving the probability distribution along the Krylov chain unchanged.
Thus, the modular spread complexity, 
measuring the mean position of this probability distribution along the Krylov chain, 
is identical across the two input categories (not shown).

\subsection{$\widehat{\mathfrak{su}}(2)_6$}
\label{sec:su2-level6}

\begin{figure}[t]
  \hypertarget{fig:su26-02}{}
  \includegraphics[width=\columnwidth]{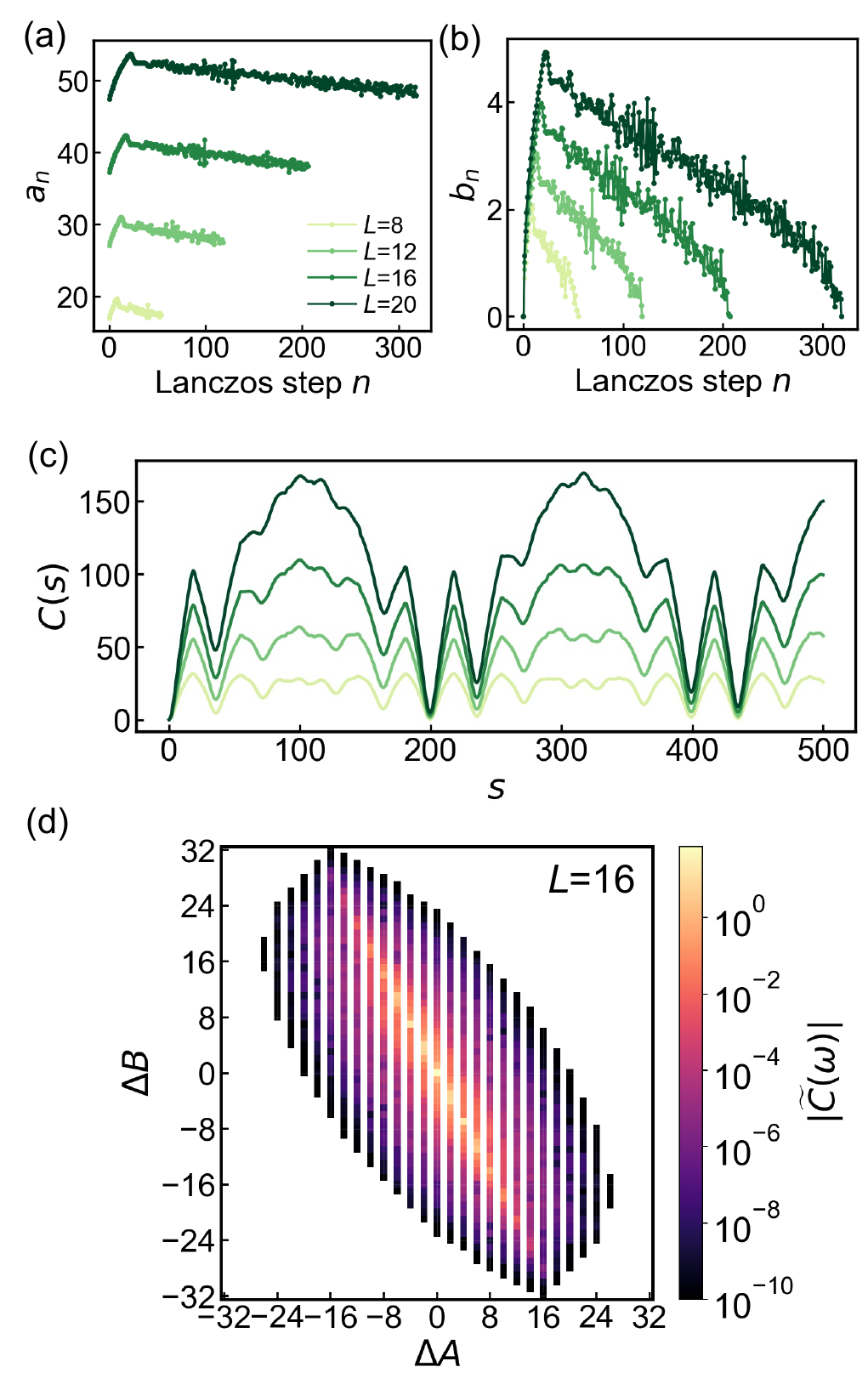}
  \caption{\label{fig:su26-02}
  Modular spread complexity for the $\widehat{\mathfrak{su}}(2)_6$ WZW input category.
  (a), (b) Diagonal and off-diagonal Lanczos coefficients, $\{a_n\}$ and $\{b_n\}$, respectively, for \mbox{$L=8$}, $12$, $16$, and $20$.
  (c) Modular spread complexity $C(s)$.
  Colors in panels (a)--(c) denote the same values of $L$.
  (d) Fourier amplitudes $|\widetilde{C}(\omega)|$ for $L=16$,
  resolved on the two-dimensional \mbox{$(\Delta A,\Delta B)$} frequency lattice, 
  where \mbox{$\omega(\Delta A, \Delta B)=\Delta A \log (\sqrt{2+\sqrt{2}}) + \Delta B\log \sqrt{2}$}.
  The finite extent of the frequency support results from the finite boundary length $L$, 
  while the vanishing amplitudes in the columns with odd $\Delta A$ demonstrate the $\mathbb{Z}_2$ extinction rule.
  }
\end{figure}

Our final example is the $\widehat{\mathfrak{su}}(2)_6$ WZW input category,
which has seven edge labels $\mathcal{I}=\{0,1/2,1,3/2,2,5/2,3\}$.
They form four quantum-dimension classes, with distinct quantum dimensions
\begin{equation}
  \begin{aligned}
    d_0&=1, & d_1&=\sqrt{2+\sqrt2},\\
    d_2&=1+\sqrt2, & d_3&=\sqrt{4+2\sqrt2}.
  \end{aligned}
  \label{eq:su26-quantum-dimensions}
\end{equation}
The edge labels $\{0,3\}$, $\{1/2,5/2\}$, $\{1,2\}$, and $\{3/2\}$
belong to these four classes, respectively, giving $N_d=3$.
An occupation number vector is therefore labeled by three integers as $\bm{n}=(L-a-b-c,a,b,c)$,
where $a$, $b$, and $c$ count the labels belonging to the classes with quantum dimensions
$d_1$, $d_2$, and $d_3$, respectively, satisfying $a,b,c\geq0$ and $a+b+c\leq L$.
The corresponding modular energy is given by
\begin{equation}
  \begin{split}
    E(a,b,c)&=(L-1)\log (16+8\sqrt{2}) \\
    & \qquad - a\log d_1 - b\log d_2 - c\log d_3.
  \end{split}
  \label{eq:su26-modular-energy}
\end{equation}
As in the $\widehat{\mathfrak{su}}(2)_4$ example, simple-current screening leaves
the residual charge group
$\widetilde{G}_{\rm sc}=\mathbb{Z}_{\gcd(2,6)}=\mathbb{Z}_2$.
In the present case, no two distinct simple-current orbits have the same quantum dimension. 
Thus, \mbox{$H_{\rm eq}=\{0\}$} and \mbox{$G_{\rm sc}=\mathbb{Z}_2$}.
The four quantum-dimension classes carry the charges
\mbox{$(q_0,q_1,q_2,q_3)=(0,1,0,1)$} in $\mathbb{Z}_2$.

Unlike the previous examples, however, the quantum dimensions 
in Eq.~\eqref{eq:su26-quantum-dimensions} are not multiplicatively independent.
They satisfy the nontrivial relation:
\begin{equation}
  d_1^3 d_2^{-1} d_3^{-1} = 1.
  \label{eq:su26-multiplicative-relation}
\end{equation}
The corresponding relation lattice is given by
\begin{equation}
  \mathcal{R}_d = \left\{ m\bm{v}^{(1)} \,\middle|\, m\in\mathbb{Z} \right\},
\end{equation}
where $\bm{v}^{(1)}=(1,-3,1,1)$. 
Adding $\bm{v}^{(1)}$ to an occupation-number vector preserves 
both the total occupation number
and their product of quantum dimensions.
Occupation-number vectors related in this way therefore have the same modular energy.
The change in residual charge generated by $\bm{v}^{(1)}$ is
\mbox{$\delta_1=-3q_1+q_2+q_3=-2=0$} in $\mathbb{Z}_2$.
Thus, the subgroup generated by the charge changes associated with
the relation lattice is trivial, $H_{\rm rel}=\{0\}$, 
and the residual charge group associated with each equivalence class of occupation number vectors is 
therefore \mbox{$G_E=G_{\rm{sc}}/H_{\rm rel}=\mathbb{Z}_2$}.
Hence, although the multiplicative relation 
identifies different occupation-number vectors with the same modular energy, 
it does not screen their residual charge. 
In other words, all occupation number vectors in each equivalence class 
share the same residual charge.

The multiplicative relation in Eq.~\eqref{eq:su26-multiplicative-relation}
reduces the number of independent
logarithmic directions from three to two.
To parameterize the resulting two-dimensional quotient lattice, 
we introduce the multiplicative generators
\begin{equation}
  d_{\alpha}=\sqrt{2+\sqrt{2}}, \qquad d_{\beta}=\sqrt{2},
\end{equation}
so that $d_1=d_{\alpha}$, $d_2=d_{\alpha}^2/d_{\beta}$, and $d_3=d_{\alpha}d_{\beta}$.
Here, $d_\beta$ is not the quantum dimension of a simple object,
but $d_\alpha$ and $d_\beta$ provide a convenient multiplicative basis: their
logarithms form an integer basis for the two-dimensional quotient lattice.
For an occupation number vector $\bm n=(L-a-b-c,a,b,c)$, 
the product of quantum dimensions can be expressed as
\begin{equation}
  d_1^a d_2^b d_3^c=d_{\alpha}^A d_{\beta}^B,
\end{equation}
where
\begin{equation}
  A:=a+2b+c,\quad B:=c-b.
\end{equation}
The integers $A$ and $B$ are exponent coordinates rather than
occupation numbers, and $B$ can be negative.
They are invariant under the relation
$\bm{n}\mapsto \bm{n}+\bm{v}^{(1)}$ and therefore label
the equivalence classes of the occupation number vectors.
In terms of these coordinates, the modular energy in Eq.~\eqref{eq:su26-modular-energy} becomes
\begin{equation}
  E(A,B) =(L-1)\log(16+8\sqrt{2}) -A\log d_{\alpha}-B\log d_{\beta}.
\end{equation}

The residual charges of the new multiplicative generators are
\mbox{$q_\alpha=q_1=1$} and \mbox{$q_\beta=q_3-q_1=0$} in $\mathbb{Z}_2$.
The total residual charge associated with an equivalence class is therefore
\begin{equation}
  Q(A,B)=Aq_\alpha+Bq_\beta=A \pmod 2.
\end{equation}
Thus, a modular-energy level can carry nonzero weight
only if $A$ is even.
Defining \mbox{$\Delta A=A^\prime-A$} and \mbox{$\Delta B=B^\prime-B$} 
for two modular-energy levels with nonzero weight,
their modular-energy difference, 
which determines a candidate frequency in the modular dynamics, is
\begin{equation}
  \omega(\Delta A,\Delta B) =\Delta A\log d_\alpha+\Delta B\log d_\beta.
\end{equation}
As both $A$ and $A^\prime$ must be even, the frequency coordinate
necessarily satisfies
\begin{equation}
  \Delta A=0\pmod 2.
\end{equation}
All frequency components with odd $\Delta A$ are therefore
excluded by vacuum-fusion constraints.
As in the previous examples, 
this parity condition is necessary but not sufficient for a nonzero Fourier amplitude. 
At finite boundary length,
the actual frequency support may be further reduced by vanishing
vacuum-fusion multiplicities and cancellations in the
Lanczos kernel.

Figures~\ref{fig:su26-02}(a) and \ref{fig:su26-02}(b) show the
diagonal and off-diagonal Lanczos coefficients for the $\widehat{\mathfrak{su}}(2)_6$ input category, respectively.
Their overall behavior resembles that of
$\widehat{\mathfrak{su}}(2)_4$: 
the coefficients initially increase and subsequently fluctuate
within an overall declining envelope.
The modular spread complexity shown in Fig.~\ref{fig:su26-02}(c) exhibits oscillations
with multiple frequencies.
Figure~\ref{fig:su26-02}(d) resolves the corresponding Fourier amplitudes on the
$(\Delta A,\Delta B)$ lattice for $L=16$.
The alternating white columns at odd $\Delta A$ provide a direct visualization of the
$\mathbb{Z}_2$ extinction rule, which survives the reduction
from the original three-dimensional occupation number lattice 
to the two-dimensional quotient lattice of equivalence classes.

\section{Discussion}
\label{sec:discussion}

The results established in this work---the vanishing of modular spread complexity 
for pointed input categories, 
the generation of candidate oscillation frequencies by quantum dimensions,
systematic frequency extinction due to vacuum-fusion constraints,
and exact level--rank invariance---demonstrate
that the modular 
Krylov dynamics provides a dynamical representation of the algebraic structure encoded in the entanglement spectrum.
In particular, 
rather than measuring the amount of entanglement, 
modular spread complexity characterizes 
how the underlying categorical data 
are manifested through spreading and oscillations in Krylov space.
The effective onsite potentials and hopping amplitudes of the Krylov chain 
are fully determined by the weighted modular-energy distribution. 
Thus, modular Krylov dynamics does not provide information independent of the entanglement spectrum 
but instead reorganizes the same spectral information into dynamical quantities, 
making structures such as frequency generation, extinction, and level--rank equivalence directly visible.

As discussed above, and as pointed out in Ref.~\cite{caputaKrylovComplexityModular2024}, 
the modular spread complexity and the modular return amplitude can be interpreted 
as complementary ways of processing and presenting the information encoded in the entanglement spectrum.
The expansion coefficients of the modular return amplitude 
are given by the raw moments of the weighted modular-energy distribution, 
as shown in Eq.~\eqref{eq:modular-return-moments}. 
By contrast, the Lanczos coefficients underlying the modular spread complexity 
can be organized in terms of its cumulants, as illustrated by Eqs.~\eqref{eq:a0}-\eqref{eq:b2}.
In the frequency domain, both quantities 
probe differences between modular-energy levels, 
although the modular spread complexity is additionally sensitive 
to the Lanczos kernel and can therefore exhibit frequency cancellations 
absent from the modular return probability.
Which representation is more useful depends on the question under consideration.
For the level--rank correspondence,
the Lanczos coefficients provide a particularly transparent interpretation.
When two weighted modular-energy distributions 
coincide up to a constant energy shift as in Eq.~\eqref{eq:lr-weight-invariance},
their raw moments generally differ at all orders, 
whereas only the first cumulant changes. 
Consequently, all diagonal Lanczos coefficients are shifted by the same constant, 
while the off-diagonal coefficients remain unchanged. 
In the corresponding Krylov chain, this amounts to adding a constant onsite potential, 
which changes the evolving state only by an overall phase 
and therefore leaves the full Krylov-site probability distribution unchanged.

Moreover, the modular spread complexity captures only the mean position of the
evolving wave packet along the Krylov chain.
The full Krylov-site probability distribution contains more detailed dynamical information, 
while the complex Krylov amplitudes additionally retain phase information that is absent from the site probabilities. 
This distinction is particularly relevant to the level--rank partners considered here. 
Their full Krylov-site probability distributions coincide at every modular time, 
and hence so do all quantities constructed solely from these distributions, 
including the modular spread complexity and all higher moments. 
Their complex Krylov amplitudes, by contrast, differ by an overall time-dependent phase 
arising from the constant shift of the modular energies. 
Thus, the level--rank correspondence established here applies to the complete probability dynamics in Krylov space, 
rather than only to the modular spread complexity.

From the perspective of topological phases, 
the modular spread complexity is sensitive to the quantum dimensions 
and vacuum-fusion multiplicities of the input fusion category.
By contrast, it does not directly probe the $F$-symbols in the fusion category 
or the braiding data of the bulk topological theory.
This limitation is a direct consequence of Eqs.~\eqref{eq:fixed-point-energy} and~\eqref{eq:lw-degeneracy-occupation},
according to which the entanglement spectrum for the contractible cut considered here is determined solely by the 
quantum dimensions and vacuum-fusion multiplicities.
Consequently, input categories with identical quantum dimensions and vacuum-fusion multiplicities 
yield the same modular dynamics in the present setting. 
More generally, modular spread complexity is not a bulk topological invariant: 
Morita-equivalent input categories can describe the same bulk topological phase 
while exhibiting different entanglement spectra and hence different modular 
dynamics~\cite{mugerSubfactorsCategoriesTopology2003,kitaevModelsGappedBoundaries2012,lootensMappingMoritaequivalentStringnet2022}.

Finally, from the perspective of quantum information,
the trivial modular dynamics associated with a flat entanglement spectrum
suggests a connection to stabilizer states~\cite{koenigQuantumComputationTuraev2010,bombinUniversalTopologicalPhase2012,ellisonPauliStabilizerModels2022,tirritoQuantifyingNonstabilizernessEntanglement2024}.
For any bipartition of a stabilizer state, 
the reduced density matrix is proportional to a projector on its support~\cite{fattalEntanglementStabilizerFormalism2004}. 
Its entanglement spectrum is therefore flat, and
the corresponding modular evolution changes the state only by an overall phase, 
resulting in vanishing modular spread complexity.
This implication is, however, one-sided. 
A flat entanglement spectrum for a particular bipartition does not imply 
that the full state is a stabilizer state or can be prepared by a Clifford circuit. 
In particular, a fixed-point Levin--Wen ground state obtained from a pointed input category 
need not itself be a stabilizer state. 
Vanishing modular spread complexity therefore follows from stabilizerness 
for a given bipartition but is not a sufficient criterion for stabilizerness of the full state.

\section{Summary and perspectives}
\label{sec:conclusion}

We have investigated modular Krylov dynamics in fixed-point Levin--Wen ground states 
to clarify how the algebraic structure of their entanglement spectra manifests itself dynamically.
Specifically, we established the following results.
First, for a contractible entanglement cut with at least two boundary links, 
we proved that the modular spread complexity vanishes identically if and only if 
the input fusion category is pointed.
Second, for non-pointed input categories, we showed that
integer linear combinations of the logarithms of the distinct quantum dimensions generate
the candidate oscillation frequencies, 
while vacuum-fusion constraints exclude particular modular-energy levels and thereby produce systematic frequency-extinction patterns.
For Wess--Zumino--Witten categories, we further developed a systematic procedure 
for deriving necessary charge constraints on the surviving frequencies. 
In particular, for $\widehat{\mathfrak{su}}(n)_k$, the residual charge group governing 
these constraints is a quotient of $\mathbb{Z}_{\gcd(n,k,2)}$; 
it is therefore trivial when either $n$ or $k$ is odd and is at most $\mathbb Z_2$ when both are even.
Finally, we established an exact level--rank duality between $\widehat{\mathfrak{su}}(n)_k$ and $\widehat{\mathfrak{su}}(k)_n$: 
their weighted modular-energy distributions coincide up to a constant energy shift, 
and their full Krylov-site probability distributions consequently agree at every modular time. 
We demonstrated these general results through explicit applications to the 
Fibonacci category and several Wess--Zumino--Witten categories.
These results provide a systematic framework for understanding 
how the algebraic structure encoded in the entanglement spectrum manifests itself 
in modular Krylov dynamics, 
thereby clarifying the relation between entanglement and complexity 
in topologically ordered quantum many-body systems.

An important direction for future research is to investigate the amplitudes of the oscillation frequencies. 
In the present work, we focused mainly on determining the candidate frequencies and deriving necessary conditions for their survival. 
The amplitude of each frequency, however, depends not only on the weighted modular-energy distribution 
but also on the corresponding Lanczos kernel. 
Accordingly, a candidate frequency may be absent either 
because the vacuum-fusion constraints exclude the relevant pairs of modular-energy levels or 
because their contributions cancel in the Lanczos kernel. 
A systematic analysis of the amplitudes may therefore clarify 
how these two mechanisms can be distinguished and what additional information 
about the vacuum-fusion multiplicities can be extracted from modular Krylov dynamics. 
It may also make it possible to distinguish theories that have the same frequency support 
but different oscillation amplitudes.

Another direction is to explore information beyond the modular spread complexity. 
The modular spread complexity describes only the mean position of the evolving wave packet on the Krylov chain, 
whereas the full Krylov-site probability distribution also contains information about 
its variance and higher moments. 
The complex Krylov amplitudes additionally retain phase information 
that is absent from the site probabilities. 
These quantities may distinguish systems whose modular spread complexities 
coincide even though their full Krylov dynamics differs. 
For the level--rank partners considered in this work, however, 
the entire Krylov-site probability distributions coincide at every modular time. 
Consequently, neither the higher moments nor any other quantity constructed solely from the site probabilities can distinguish them. 
Their complex Krylov amplitudes differ only by an overall time-dependent phase associated with the constant shift of the modular energies.
We emphasize that the dynamics on the Krylov chain is fully determined by the Lanczos coefficients, 
indicating that any quantity constructed from modular Krylov dynamics 
represents information already encoded in the entanglement spectrum.

It is also important to investigate perturbations away from the fixed point 
and the behavior of modular Krylov dynamics under renormalization-group flow.
In general, the entanglement spectrum is not invariant within a quantum phase, 
and hence neither the modular spread complexity nor the full modular Krylov dynamics is a bulk topological invariant.
Nevertheless, tracking how the weighted modular-energy distribution, 
Lanczos coefficients, and frequency structure evolve under perturbations 
may provide an information-theoretic perspective on renormalization and the stability of topological phases.
This question is particularly relevant because Morita-equivalent input categories can describe the same bulk
topological phase while exhibiting different entanglement spectra at their respective fixed points.
It would therefore be useful to study how modular Krylov dynamics 
evolves along physically specified deformations between different microscopic realizations of the same bulk phase.

Further extensions include changing the geometry of the entanglement cut and incorporating 
symmetry~\cite{caputaGrowthBlockdiagonalOperators2025,caputaSymmetryresolvedSpreadComplexity2026,kottaSymmetryresolvedKrylovComplexity2026}.
Noncontractible cuts and topologically resolved sectors may reveal additional universal 
information that is absent for the contractible cut employed in this study.
Multipartite partitions may likewise provide access to correlations that cannot be captured by
a single bipartition.
For symmetry-protected topological phases, 
incorporating the symmetry action on Schmidt states may clarify how symmetry protection and boundary anomalies are reflected in modular dynamics.
It would also be interesting to extend the present analysis to chiral topological phases, 
which lie beyond the non-chiral string-net realizations addressed in this work.
Finally, the one-sided relation between stabilizerness and vanishing modular spread complexity 
motivates investigating whether modular Krylov dynamics can characterize deviations from stabilizer structure, 
particularly in connection with recent work on nonlocal 
magic~\cite{caoGravitationalBackreactionMagical2025,korbanyLongrangeNonstabilizernessTopologically2026, zhangExtensiveLongrangeMagic2026, torreNonLocalMagicEntanglement2026, sierantExactQuantificationNonlocal2026a}.

\section*{Acknowledgments}
S.I. was supported by the Program for Leading Graduate Schools (MERIT-WINGS) 
and Hirose Foundation.
S.I. thanks Ippo Orii and Haruki Yagi for a fruitful discussion on category theory.
S.I. is also grateful to the participants of CFT Camp for their valuable comments 
and constructive discussions regarding the representation theory of affine Lie algebras.
The authors thank the Yukawa Institute for Theoretical Physics at Kyoto University. Discussions during the YITP workshop YITP-W-26-07 were useful to complete this work.
This work was supported by JSPS KAKENHI Grant No. JP25H01247 and No. JP26H02011.
The authors used ChatGPT (OpenAI) to assist with analytical derivations, 
the development and review of the numerical simulation code,
and manuscript preparation; all output was independently verified by the authors.

\appendix

\section{Lanczos-kernel cancellation due to reflection symmetry}
\label{app:kernel-cancellation}

Equation~\eqref{eq:modular-spread-complexity-fourier-amplitude} expresses 
each Fourier coefficient of the modular spread complexity 
as a sum of products of weighted modular-energy distribution and the Lanczos kernel.
In Sec.~\ref{sec:extinction-rule}, we discussed 
how vacuum-fusion constraints restrict 
the support of the weighted modular-energy distribution and thereby
constrain the frequency support of the modular spread complexity.
However, the Lanczos kernel associated with an energy pair may also vanish,
thereby suppressing the corresponding contribution to a frequency component.
In this appendix, we show how reflection symmetry of the Krylov
chain can force this kernel to vanish and illustrate the resulting
frequency extinction with a simple three-site example.

\subsection{Jacobi matrix and its eigenvectors}

Let us consider a finite Krylov chain of dimension $N$ 
with basis $\{\ket{K_n}\}_{n=0}^{N-1}$.
The restriction of the modular Hamiltonian to this subspace is
represented by the Jacobi matrix $J$, whose nonzero entries are 
given by Lanczos coefficients as
\begin{equation}
  J_{n,n}=a_n, \qquad J_{n-1,n}=J_{n,n-1}=b_n,
\end{equation}
where $b_n>0$ for $1\leq n\leq N-1$.
Since spread complexity is the mean position of the evolving wave packet 
on the Krylov chain, we introduce the corresponding position operator as
\begin{equation}
  \hat{n}_K=\sum_{n=0}^{N-1}n\ket{K_n}\bra{K_n}.
  \label{eq:app-position-operator}
\end{equation}
Then, the spread complexity can be expressed as the expectation value of the position operator,
\begin{equation}
  C(s)= \expval{e^{isJ}\hat n_K e^{-isJ}}{K_0}.
\end{equation}

Let $\ket{u_i}$ be a normalized eigenvector of $J$ with eigenvalue $E_i$. 
To make the discussion self-contained, we establish two properties of 
the eigenvalues and eigenvectors of an irreducible Jacobi matrix~\cite{viswanathRecursionMethodApplication1994,genestPersymmetricJacobiMatrices2017}.

\textbf{\textit{Property 1.}}
Every eigenvector of an irreducible Jacobi matrix has nonzero overlap with the first site.

\textit{Proof.} Let $\ket{u_i}=\sum_{n=0}^{N-1}u_{i,n}\ket{K_n}$ be an eigenvector of $J$ with eigenvalue $E_i$.
The characteristic equation $J\ket{u_i}=E_i\ket{u_i}$ gives the recurrence relation
\begin{equation}
  b_{n+1}u_{i,n+1}+(a_n-E_i)u_{i,n}+b_nu_{i,n-1}=0, 
  \label{eq:app-recurrence-relation}
\end{equation}
for $0\leq n\leq N-1$
with the boundary conditions $b_0=0$ and $u_{i,-1}=0$.
Suppose that $u_{i,0}=0$. Then, the recurrence relation gives $b_1u_{i,1}=0$, 
which implies $u_{i,1}=0$ since $b_1>0$. 
By induction, we find that $u_{i,n}=0$ for all $n$, 
which contradicts the normalization of $\ket{u_i}$. Therefore, $u_{i,0}\neq0$.
$\blacksquare$

\textbf{\textit{Property 2.}}
The eigenvalues of an irreducible Jacobi matrix are real and nondegenerate.

\textit{Proof.} Since $J$ is a real symmetric matrix, all its eigenvalues are real. 
Suppose that an eigenvalue $E_i$ is degenerate. 
Then, there exist two linearly independent real eigenvectors $\ket{u_i}$ and $\ket{v_i}$ 
satisfying \mbox{$J\ket{u_i}=E_i\ket{u_i}$} and \mbox{$J\ket{v_i}=E_i\ket{v_i}$}.
By Property 1, their first components are nonzero, and their overall signs can be chosen such that
$u_{i,0}>0$ and $v_{i,0}>0$. 
Then, we can construct the linear combination 
\begin{equation}
  \ket{w} = v_{i,0}\ket{u_i} - u_{i,0}\ket{v_i}.
\end{equation}
Since $\ket{u_i}$ and $\ket{v_i}$ are linearly independent, $\ket{w}\neq0$.
However, its first component vanishes, which contradicts Property~1.
Thus, every eigenspace is one-dimensional, and all eigenvalues must be nondegenerate.
$\blacksquare$

The preceding results are general properties of irreducible Jacobi matrices 
and do not rely on the modular origin of the dynamics.
Having established these properties, 
we can now identify the first components of the eigenvectors with 
the weighted modular-energy distribution introduced in
Sec.~\ref{sec:spectral-measure}.
This identification follows from the Schmidt decomposition
of the initial state and remains valid when the modular
energies are degenerate.

\subsection{Bright states and the Krylov subspace}

Recall that $K=K_A\otimes I_B$ and
$\ket{K_0}=\ket{\psi(0)}$.
For each distinct modular energy $E_i$, we define the normalized state as
\begin{equation}
  \ket{B_i} :=\frac{1}{\sqrt{g_i}} \sum_{\alpha=1}^{g_i}\ket{i,\alpha}_A\ket{i,\alpha}_B.
  \label{eq:app-bright-state}
\end{equation}
Each $\ket{B_i}$ belongs to the $g_i\dim \mathcal{H}_B$-dimensional eigenspace associated with $E_i$ and satisfies
\begin{equation}
  \braket{B_i}{B_j}=\delta_{ij}, \qquad K\ket{B_i}=E_i\ket{B_i}.
\end{equation}
Grouping the Schmidt terms in
Eq.~\eqref{eq:schmidt-modular-energy} according to their modular energies
therefore gives
\begin{equation}
  \ket{K_0}=\sum_i\sqrt{g_i}\,e^{-E_i/2}\ket{B_i}=\sum_i\sqrt{W_i}\ket{B_i}.
  \label{eq:app-initial-bright-decomposition}
\end{equation}
Equivalently, let $\Pi_i$ denote the spectral projector of $K$ onto the eigenspace with eigenvalue $E_i$ as
\begin{equation}
  \Pi_i = \left( \sum_{\alpha=1}^{g_i} \ket{i,\alpha}_A\bra{i,\alpha}_A \right) \otimes I_B.
\end{equation}
Then
\begin{equation}
  \Pi_i\ket{K_0}=\sqrt{W_i}\ket{B_i}, \qquad \bra{K_0}\Pi_i\ket{K_0}=W_i.
  \label{eq:app-projected-weight}
\end{equation}
Thus, $\ket{B_i}$ is the normalized component of the initial
state in the corresponding modular-energy eigenspace.
Eq.~\eqref{eq:app-initial-bright-decomposition} gives
\begin{equation}
  K^m\ket{K_0} =\sum_i E_i^m\sqrt{W_i}\ket{B_i}.
  \label{eq:app-bright-evolution}
\end{equation}
Thus, repeated action of $K$ changes only the coefficients of the bright-state superposition
and never drives the state outside the subspace spanned by $\ket{B_i}$.
Therefore, any state in this eigenspace that is orthogonal to $\ket{B_i}$
has zero overlap with $K^m\ket{K_0}$ for every nonnegative integer $m$. 
Such states do not participate in the Krylov dynamics.
For this reason, we refer to $\ket{B_i}$ as the bright state at modular energy $E_i$.

As defined in Eq.~\eqref{eq:Krylov-subspace}, the Krylov subspace is spanned by $\{K^m\ket{K_0}\}_{m=0}^{N-1}$.
Eq.~\eqref{eq:app-bright-evolution} shows that the 
Krylov subspace is contained in the span of the bright states,
\begin{equation}
  \mathcal K_N = \operatorname{Span}_{\mathbb{C}}\{K^m\ket{K_0}\}_{m=0}^{N-1}\subseteq \operatorname{Span}_{\mathbb{C}}\{\ket{B_i}\}.
  \label{eq:app-krylov-in-bright}
\end{equation}
Conversely, 
for each distinct modular energy $E_i$ with $W_i>0$, 
Lagrange interpolation expresses the corresponding bright state as a polynomial in $K$ acting on the initial state:
\begin{equation}
  \ket{B_i} =\frac{1}{\sqrt{W_i}} \left[ \prod_{j\neq i} \frac{K-E_jI}{E_i-E_j} \right]\ket{K_0}.
  \label{eq:app-bright-in-krylov}
\end{equation}
The product runs over the other distinct modular energies.
Each bright state therefore belongs to the Krylov subspace and hence
\begin{equation}
  \operatorname{Span}_{\mathbb{C}}\{\ket{B_i}\} \subseteq \mathcal K_N.
\end{equation}
Combining this with Eq.~\eqref{eq:app-krylov-in-bright} gives
\begin{equation}
  \mathcal K_N
  =\operatorname{Span}_{\mathbb{C}}\{\ket{B_i}\}.
\end{equation}
In particular, the Krylov dimension $N$ equals the number of
distinct modular energies with nonzero weight, irrespective of their degeneracies.

Since $J$ represents the restriction of $K$ to the Krylov subspace,
its normalized eigenvector at energy $E_i$ is precisely
$\ket{B_i}$, up to an overall phase.
We choose this phase so that
$\ket{u_i}=\ket{B_i}$.
Eq.~\eqref{eq:app-initial-bright-decomposition} then implies
\begin{equation}
  \braket{K_0}{u_i}=\sqrt{W_i}>0.
  \label{eq:app-overlap-weight}
\end{equation}
Thus, the eigenvectors $\ket{u_i}$ of the Jacobi matrix represent the bright states of the original modular Hamiltonian 
but do not retain the degeneracy of the corresponding modular eigenspaces.
Nevertheless, the first component of each eigenvector can be chosen to be positive and 
equal to the square root of the corresponding spectral weight, 
which includes the degeneracy factor.
Finally, using $\ket{K_n}=P_n(K)\ket{K_0}$ and the real
coefficients of $P_n$, we obtain
\begin{equation}
  \braket{K_n}{u_i}=\bra{K_0}P_n(K)\ket{u_i} =\sqrt{W_i}\,P_n(E_i).
  \label{eq:app-eigenvector-polynomials}
\end{equation}
The original tridiagonal Jacobi matrix $J$ is represented in the Krylov basis $\{\ket{K_n}\}$, 
while $\ket{u_i}$ form its eigenbasis. 
Thus, the left-hand side of Eq.~\eqref{eq:app-eigenvector-polynomials} gives
the entries of the change-of-basis matrix between the Krylov basis and the eigenbasis of $J$.
Each entry is given by the product of the square root of the spectral weight 
and the orthonormal polynomial evaluated at the corresponding eigenvalue.

\subsection{Reflection-symmetry selection rule for the Lanczos kernel}

We now define the Lanczos kernel and show how reflection symmetry of the Krylov chain
can force it to vanish.
For a pair of distinct modular energies $E_i$ and $E_j$,
we define the Lanczos kernel by
\begin{equation}
  \mathcal L(E_i,E_j):=\sum_{n=0}^{N-1}nP_n(E_i)P_n(E_j)
\end{equation}
Using Eqs.~\eqref{eq:app-position-operator} and~\eqref{eq:app-eigenvector-polynomials},
the matrix elements of the position operator between modular-energy eigenvectors are
\begin{equation}
  \bra{u_i}\hat n_K\ket{u_j} =\sqrt{W_iW_j}\,\mathcal{L}(E_i,E_j).
  \label{eq:app-kernel-position}
\end{equation}
We recall that the Fourier coefficients of the modular spread complexity are given by
\begin{equation}
  \widetilde C(\omega)
  =\sum_{i,j:E_i-E_j=\omega}
  W_iW_j\,\mathcal L(E_i,E_j).
  \label{eq:app-kernel-fourier}
\end{equation}

Suppose that the Lanczos coefficients satisfy the reflection-symmetry conditions
\begin{align}
  a_n&=a_{N-1-n}, &&0\leq n\leq N-1,\\
  b_n&=b_{N-n}, &&1\leq n\leq N-1.
  \label{eq:app-reflection-coefficients}
\end{align}
These conditions make the Krylov chain invariant under the reflection
\begin{equation}
  R\ket{K_n}=\ket{K_{N-1-n}}, \qquad R^2=1,
  \label{eq:app-reflection-operator}
\end{equation}
where $R$ is the reflection operator, and its matrix representation in the Krylov basis is 
given by $R_{ij} = \delta_{i,N-1-j}$.
By construction, $R$ commutes with the Jacobi matrix $RJR=J$.
Therefore, $J$ and $R$ are simultaneously diagonalizable.
Such a reflection-symmetric Jacobi matrix is referred to as a persymmetric Jacobi matrix~\cite{genestPersymmetricJacobiMatrices2017}.
Since the eigenvectors of $J$ 
are nondegenerate by Property 2, each eigenvector of $J$ is also an eigenvector of $R$.
As $R^2=1$, the eigenvalues of $R$ are $\pm1$, and we have
\begin{equation}
  R\ket{u_i}=\eta_i\ket{u_i}, \qquad \eta_i=\pm1.
  \label{eq:app-reflection-eigenvalue}
\end{equation}

Using Eq.~\eqref{eq:app-reflection-operator}, the position operator transforms as
\begin{equation}
  R\hat{n}_KR=(N-1)\hat{I}-\hat{n}_K,
\end{equation}
where $\hat{I}$ is the identity operator on the Krylov subspace.
Equivalently, the position measured relative to the center
of the chain,
$\hat n_K-(N-1)\hat{I}/2$, is odd under reflection.
Taking matrix elements between modular-energy eigenvectors gives
\begin{equation}
  (1+\eta_i\eta_j)\bra{u_i}\hat{n}_K\ket{u_j} =(N-1)\delta_{ij}.
\end{equation}
For distinct eigenstates, i.e. $i\neq j$, with the same reflection parity $\eta_i=\eta_j$, 
we obtain
\begin{equation}
  \mathcal{L}(E_i,E_j)=0.
  \label{eq:app-kernel-parity-rule}
\end{equation}
Thus, among pairs of distinct eigenstates, only pairs with opposite reflection parity can contribute
to nonzero-frequency components of the modular spread complexity.

Equation~\eqref{eq:app-kernel-parity-rule} is a selection rule
for individual energy pairs.
If several pairs have the same energy difference, 
this selection rule guarantees the absence of the corresponding frequency only when the two states in every such
pair have the same reflection parity.
An opposite-parity pair is not forbidden by this selection rule, 
although its matrix element may still vanish for other reasons.

\subsection{Three-site example of kernel cancellation}

In this section, we illustrate Lanczos-kernel cancellation due to reflection symmetry 
using a simple three-site example.
Consider the reflection-symmetric Jacobi matrix
\begin{equation}
  J=\begin{pmatrix}
    a & b & 0\\
    b & a & b\\
    0 & b & a
  \end{pmatrix},
  \label{eq:app-three-site-jacobi}
\end{equation}
with $b>0$.
Defining $\Delta=\sqrt{2}\,b$, the three eigenvalues and corresponding
normalized eigenvectors are
\begin{align}
  E_-&=a-\Delta,    &\ket{u_-}&=\frac{1}{2}\begin{pmatrix}1\\-\sqrt{2}\\1\end{pmatrix},\\
  E_0&=a,           &\ket{u_0}&=\frac{1}{\sqrt{2}}\begin{pmatrix}1\\0\\-1\end{pmatrix},\\
  E_+&=a+\Delta,    &\ket{u_+}&=\frac{1}{2}\begin{pmatrix}1\\\sqrt{2}\\1\end{pmatrix}.
\end{align}
The corresponding spectral weights, given by the squared first component 
of each eigenvector, are
\begin{equation}
  W(E_-)=\frac{1}{4},\qquad W(E_0)=\frac{1}{2},\qquad W(E_+)=\frac{1}{4}.
\end{equation}
The reflection operator is
\begin{equation}
  R=\begin{pmatrix}
    0 & 0 & 1\\
    0 & 1 & 0\\
    1 & 0 & 0
  \end{pmatrix},
\end{equation}
and the eigenvectors have reflection parities $\eta_-=\eta_+=1$ and $\eta_0=-1$.
Thus, the eigenstates at $E_-$ and $E_+$ are even under reflection,
whereas the eigenstate at $E_0$ is odd.
All three spectral weights are strictly positive, 
so the set of energy differences is
\begin{equation}
  \Omega_{E} =\{0,\pm\Delta,\pm2\Delta\}.
\end{equation}

However, as the two outer-energy eigenstates have the same reflection parity, 
the selection rule in Eq.~\eqref{eq:app-kernel-parity-rule} implies that their Lanczos kernel vanishes.
This cancellation can be verified directly from the orthonormal polynomials.
The orthonormal polynomials associated with
Eq.~\eqref{eq:app-three-site-jacobi} are
\begin{align}
  P_0(E)&=1,\\
  P_1(E)&=\frac{E-a}{b},\\
  P_2(E)&=\frac{(E-a)^2-b^2}{b^2}.
\end{align}
Evaluating these polynomials at the two outer energies gives
\begin{equation}
  P_1(E_\pm)=\pm\sqrt{2}, \qquad P_2(E_\pm)=1.
\end{equation}
The Lanczos kernel connecting them therefore vanishes explicitly:
\begin{align}
  \mathcal L(E_+,E_-) &=P_1(E_+)P_1(E_-) +2P_2(E_+)P_2(E_-)\notag\\
  &=(\sqrt{2})(-\sqrt{2}) + 2\cdot1\cdot1=0.
  \label{eq:app-three-site-kernel-zero}
\end{align}
The frequency $2\Delta=E_+-E_-$ is produced only by this energy pair. Hence
\begin{equation}
  \widetilde{C}(\omega=\pm2\Delta)=0,
\end{equation}
despite the nonzero spectral weights at both energies.

The full time dependence makes the distinction between the two quantities explicit.
The modular return amplitude is
\begin{equation}
  G(s)=e^{-ias} \frac{1+\cos(\Delta s)}{2},
\end{equation}
and the return probability is
\begin{equation}
  |G(s)|^2= \frac38+\frac12\cos(\Delta s) +\frac18\cos(2\Delta s),
  \label{eq:app-three-site-return}
\end{equation}
which includes the frequency $2\Delta$.
By contrast, direct evaluation of the modular spread complexity gives
\begin{equation}
  C(s)=1-\cos(\Delta s).
  \label{eq:app-three-site-complexity}
\end{equation}
Thus,
\begin{equation}
  \operatorname{supp}\widetilde{C} =\{0,\pm\Delta\} \subsetneq\Omega_{E}.
\end{equation}
The modular return probability detects the outer energy difference,
while its contribution to the modular spread complexity vanishes
because of the reflection-parity selection rule.

This example can also be realized by a normalized reduced
density matrix, rather than only at the level of an abstract Jacobi matrix.
Consider the normalized reduced density matrix
\begin{equation}
  \rho_A= \left(\frac{1}{4} \right) \oplus\frac{1}{8} I_4 \oplus\frac{1}{16}I_4,
  \label{eq:app-three-site-density-matrix}
\end{equation}
where $I_4$ denotes the four-dimensional identity matrix.
Its distinct modular energies are
$\log4$, $\log8$, and $\log16$, with degeneracies $1$, $4$, and $4$, respectively.
The corresponding spectral weights are
\begin{equation}
  W(\log4)=\frac14,\qquad
  W(\log8)=\frac12,\qquad
  W(\log16)=\frac14.
\end{equation}
The resulting Jacobi matrix is precisely
Eq.~\eqref{eq:app-three-site-jacobi}, with
\begin{equation}
  a=\log8, \qquad b=\frac{\log2}{\sqrt2}, \qquad \Delta=\log2.
\end{equation}

This example establishes that a frequency generated by modular-energy levels with nonzero spectral weights 
can nevertheless be absent from the spread
complexity solely because the corresponding Lanczos kernel vanishes.
It illustrates this mechanism independently of any particular
string-net realization; in particular, no realization by a WZW input category is assumed.
In the string-net setting, the same mechanism can eliminate
a frequency after the support allowed by vacuum fusion has 
been determined and is therefore distinct from
fusion-induced frequency extinction.



\bibliography{modular-Krylov-TO}

\end{document}